%% file: main.tex
\RequirePackage{fix-cm}
\documentclass[twocolumn,epjc3]{svjour3}

\smartqed
\usepackage[utf8]{inputenc}
\usepackage[T1]{fontenc}
\usepackage{subfig}
\usepackage{graphicx}
\usepackage{longtable}
\usepackage[abs]{overpic}
\usepackage{multirow}
\usepackage{braket}
\usepackage{lipsum}
\usepackage{comment}
\usepackage{amsmath}
\usepackage{float}
\usepackage{pgffor}
\usepackage{booktabs}
\usepackage{color}
\usepackage{hyperref}
\usepackage[switch]{lineno}
\usepackage{scalerel}

\usepackage{microtype}
\usepackage{ifthen}  
\newboolean{uprightparticles} 
\setboolean{uprightparticles}{false}

\usepackage{flushend}
\usepackage[numbers,sort&compress]{natbib}
\usepackage[leftcaption]{sidecap}
\pdfoutput=1
\usepackage{comment}
\usepackage{xcolor}
\usepackage{xurl}
\usepackage{testhyphens}
\usepackage{hyphenat}
\usepackage{newtxtext}
\usepackage{newtxmath}
\usepackage{bm}
\usepackage{siunitx}
\DeclareSIUnit{\standarddev}{\text{\ensuremath{\sigma}}}
\DeclareSIUnit{\stddev}{\standarddev}
\DeclareSIUnit{\keV}{\text{keV}}
\DeclareSIUnit[per-mode=symbol]{\clight}{\text{\ensuremath{c}}}
\DeclareSIUnit[per-mode=symbol]{\keVc}{\keV\per\clight}
\DeclareSIUnit[per-mode=symbol]{\MeVc}{\MeV\per\clight}
\DeclareSIUnit[per-mode=symbol]{\GeVc}{\GeV\per\clight}
\DeclareSIUnit[per-mode=symbol]{\TeVc}{\TeV\per\clight}
\DeclareSIUnit[per-mode=symbol]{\Xzero}{\text{\ensuremath{X_0}}}

\journalname{Eur. Phys. J. C}

\makeatletter

\newcommand{\checknextarg}{\@ifnextchar\bgroup{\nolinebreak\gobblenextarg}{}}
\newcommand{\gobblenextarg}[1]{ \textsuperscript{\nolinebreak\hspace{-4pt}\mbox{\nolinebreak$^,$\nolinebreak\ref{#1}\nolinebreak}\nolinebreak} \@ifnextchar\bgroup{\gobblenextarg}{}}

\usepackage{placeins}

\begin{document}

\title{Performance of a SHiP calorimeter system  prototype with CERN SPS test beams}

\author{Walter~Bonivento\thanksref{addr1} \and 
        Volker~B\"uscher\thanksref{addr2} \and 
        Matei~Climescu\thanksref{e1,addr2,addr3} \and 
        Claudia~Caterina~Delogu\thanksref{addr2,addr4} \and
        Sebastian~Ritter\thanksref{e2,addr2} \and 
        Kirill~Skovpen\thanksref{addr3} \and 
        Rainer~Wanke\thanksref{addr2}
}

\thankstext{e1}{Corresponding author. \email{matclim@cern.ch}}
\thankstext{e2}{Corresponding author. \email{sebastian.ritter@cern.de}}

\institute{Sezione INFN di Cagliari, Strada provinciale per Sestu, Km 1, 09042 Monserrato CA, Italy \label{addr1} \and
           University of Mainz, Institute for Physics, Staudingerweg 7, 55128 Mainz, Germany  \label{addr2} \and
           Ghent University, Proeftuinstraat 86, 9000 Gent, Belgium \label{addr3} \and
           \emph{Present Address:} Sezione INFN di Genova, presso Dipartimento di Fisica, Via Dodecaneso 33, 16146 Genova GE, Italy \label{addr4}
}

\authorrunning{W. Bonivento et al.}

\maketitle 

\input{sections/abstract}

\input{sections/introduction}
\section{The SHiP experiment and its calorimeter system}
\label{sec:SHiPex}
\input{sections/SHIP_physics}

\input{sections/SHIP_calo}

\input{sections/prototype}
\input{sections/data_processing}
\input{sections/simulation}
\input{sections/energy}
\input{sections/analysis}

\input{sections/pointing}

\input{sections/conclusions}
\input{sections/acknowledgments}
\FloatBarrier
\bibliographystyle{epjc} %
\bibliography{references}%

\clearpage

\end{document}

%% file: sections/abstract.tex
\begin{abstract}
  \noindent
The SHiP calorimeter system  is designed for particle identification and shower directionality reconstruction.
In this paper, we describe performance studies of a calorimeter prototype, including both electromagnetic and hadronic sections, in a beam test at the CERN SPS in May~2025. We first describe the system design for the SHiP experiment and then present the prototype beam test results. In simulation tuned to the beam-test data, electrons, muons and hadrons are identified with efficiencies of about \qty{99}{\%} or higher and low misidentification between \qtylist{15;300}{GeV}. The direction of electromagnetic showers is reconstructed with an angular resolution of \qty{15}{mrad} at \qty{10}{GeV}. These tests validate the design concepts chosen for the detector system.

\end{abstract}

%% file: sections/introduction.tex
\section{Introduction}

In 2024, the SHiP experiment, together with the associated Beam Dump Facility (BDF) 
was selected for the future
physics exploitation of the ECN3 experimental facility at the SPS~\cite{SHiP:ECN3TP,Climescu:2026ecn3}. The SHiP experiment is a
general-purpose intensity-frontier setup designed to search for physics beyond the Standard
Model in the domain of Feebly Interacting Particles at the GeV scale~\cite{Anelli:2015pba,SHiP:2021nfo}.
The construction plan foresees commissioning of the facility
and detector, and start of operation in advance of Long Shutdown 4, with a programme of
exploration for 15 years of data taking. By exploring unique regions of parameter space for
feebly interacting particles in the \unit{\GeVc^2} mass range, the SHiP experiment will complement
ongoing searches at the LHC and searches at future colliders.

This paper describes the results of the May 2025 beam test of a prototype of the SHiP calo\-rimeter system, including an ECAL and an HCAL detector.

In Sect.~\ref{sec:SHiPex} we describe the SHiP physics goals and the design of the SHiP calorimeter system. The prototype, the beam test and the data sets are described in Sect.~\ref{sec:proto}. The signal calibration and the saturation effects are described in Sect.~\ref{sec:processing}, together with how each analysis treats them, and the simulation in Sect.~\ref{sec:sim}. The energy measurement, including the event reconstruction, the energy calibration, the linearity and the electromagnetic energy resolution, is presented in Sect.~\ref{sec:energy}. The particle identification with the combined ECAL and HCAL and its performance are presented in Sect.~\ref{sec:ana}. The reconstruction of the shower direction with the ECAL alone, with its own saturation corrections and simulation, and its angular resolution are presented in Sect.~\ref{sec:direction}. The conclusions are given in Sect.~\ref{sec:discussion}.

%% file: sections/SHIP_physics.tex
\subsection{SHiP physics}
\label{sec:phys}

The parameter space for potential new particles that could extend the SM spans a vast range of masses
and coupling constants, requiring a broad-gauged experimental approach. The SHiP experiment is designed to explore this uncharted territory by pushing the limits of the coupling frontier. 
The main BSM targets of SHiP are feebly-interacting particles (FIPs) with mass in the 0.05 to 5 GeV/c$^2$ range~\cite{Alekhin:2015byh}. This domain is
special and attractive for several reasons: (i) current collider experiments and experiments at future colliders have limited potential to explore this range; (ii) the possibility to copiously produce these particles
by decays of numerous mesons and have thousands of events, which may allow, in case of discovery, to
reconstruct the properties of the FIP and test if it is involved in the resolution of the BSM problems; (iii)
synergy between laboratory probes and cosmological/astrophysical observations, that define the target
FIP parameter space in terms of coupling from below and from above.

SHiP’s search for FIP decay signatures is designed to be performed in a near-zero background
environment.
 These particles, predicted in many well-motivated extensions of the SM, could provide
crucial insights into some of the most profound open questions, such as the origin of neutrino masses,
the nature of dark matter, and the mechanism behind baryogenesis.
With the use of the SPS high-intensity proton beam and a detector capable of reconstructing a very
wide range of multi-body final states, SHiP is specifically designed to directly and generically search for
decays of FIPs that couple feebly to SM particles. Some of the most compelling candidates include: Heavy Neutral Leptons (HNLs), which are predicted in see-saw models, offer a natural explanation
for neutrino oscillations and masses and the observed matter-antimatter asymmetry via leptogenesis;
Dark Scalars and Dark Photons, which emerge from Higgs-portal and vector-portal models, respectively,  provide a potential link between the SM and a hidden sector, could play a role
in explaining dark matter, or be involved in inflation; and 
Axion-like Particles (ALPs), which arise in many extensions of the SM,  can be viable dark
matter candidates, or mediate the interactions between SM and hidden sectors.

The observation of a GeV/c$^2$-mass FIP may also shed light on the existence of new physics at
much higher scales. For instance, ALPs couple to the SM via non-renormalizable operators, with the
dimensional coupling closely related to the scale of the ultraviolet completion of the model. Detecting
ALPs and extracting the value of the coupling would allow identifying the scale, similar to how meson
factories constrain new physics scales by the non-observation of modifications to rare meson decays.
To achieve the highest sensitivity to new physics, SHiP implements a multilayered background
suppression and control strategy, combining optimized shielding, high-granularity background tagger
systems, precise timing and tracking information, and particle identification. 

One of the primary sources
of background originates from neutrino-induced interactions, where high-energy neutrinos produced in
the proton-beam interactions may generate secondary particles that mimic FIP decays. Another significant background source is the high flux of muons generated in the beam dump. They are capable
of producing background through deep-inelastic interactions with the material of the detector, but also
combinatorial background from random muons forming fake vertices. 

The SHiP experiment uses a heavy and dense target and a hadron absorber to minimise muons
and neutrinos coming from decay in flight of pions and kaons, and a dedicated muon shield that significantly reduces the flux of muons before they reach the fiducial volume of the detector systems. These
are complemented by high-efficiency background tagger systems, capable of rejecting interactions that
could produce background-like signals. A large helium-filled decay region further minimizes material
interactions that could contribute to secondary backgrounds in the search for decay signatures, while
precise timing and topological selection criteria provide additional discrimination power.

The SHiP experiment is uniquely positioned to explore vast regions of parameter space that remain
unconstrained. Its ability to detect long-lived particles will extend well below the coupling strengths
currently probed by accelerator-based experiments. In the benchmarks tested, SHiP’s sensitivity reaches
2-4 orders of magnitude in the coupling scale beyond current experimental bounds. For fixed couplings,
the span in mass may be over 1-2 orders of magnitude. Hence, SHiP can measure thousands of events
for couplings that are orders of magnitude below the current limits, offering not just discovery potential
but also the opportunity to characterise new physics with unprecedented precision. 

The broad range of signals to which the SHiP experiment
is sensitive can be classified into two main categories: fully
and partially reconstructed decays. The former category refers
to decays where there are at least two charged particles and
no invisible final state particles, examples are DP$\to X^{\pm}X^{\mp}$
and HNL$\to$X$^{\pm}$Y$^{\mp}$, with X=e,$\mu$,$\tau$,$\pi$. The latter category refers to decays with
at least two charged particles and at least one invisible particle in the final state, e.g. HNL$\to$X$^{\pm}X^{\mp}\nu(\bar{\nu})$. In all cases, the
experimental signature consists of an isolated vertex with
a total momentum vector that extrapolates accurately back
to the proton interaction region for fully reconstructed final
states, and with a slightly wider distribution of impact parameters for partially reconstructed final states.

%% file: sections/SHIP_calo.tex
\subsection{The SHiP particle identification system}
\label{sec:calo}
An integrated particle identification system located downstream of the main tracker includes, as a baseline option, an electromagnetic calorimeter (ECAL) to
reconstruct electrons and photons, and a compact hadron sampling calorimeter (HCAL) 
to provide high-efficiency muon-to-hadron discrimination in a wide momentum range \cite{Climescu:2025kdj}. 

Final-state reconstruction of electromagnetic particles is essential for fully characterizing the BSM physics possibly detected by SHiP. Indeed, some FIP final states include (such as e.g. HNL$\to X^{\mp}\pi^{\pm}\pi^0 $ or DP$\to \pi^{+} \pi^{-} \pi^{0}$)  or are completely made of (such as e.g. HNL$\to \nu\pi^0 $ and ALP$\to \gamma \gamma$) neutral particles in the decay, which ultimately lead to photons impinging on the calorimeter as an essential part of the signal.

In the event of the observation of a significant number of FIP candidates, with the decay into one or more final-state charged particles, to possibly shed light on the nature of the discovered new particle, the identification of the final states, whether they are electrons, muons, or hadrons, is needed. Assuming a handful of FIP events are observed in the range between a few and a thousand, a reasonable target for particle identification would be $>99\%$ purity in a momentum range between 2 and 150~GeV.

Particle identification is also important for signal vs. background rejection, in particular for the neutrino-induced background. Neutrino interactions in the material around the decay volume, as well as the residual muon flux, produce charged muons and pions that can form vertices resembling a FIP decay. Separating muons, pions and electrons in the calorimeter system therefore allows such neutrino-like backgrounds to be identified and rejected.

If only photons are present in the final state, mass reconstruction using calorimeter information alone becomes essential to characterize the new physics. Mass reconstruction may also help suppress background from neutral pions, which may arise, e.g., from neutrino coherent scattering.  

Mass reconstruction requires not only energy measurement in the 2-30 GeV range, but also precise photon-angle reconstruction.

Very few experiments have optimized their calorimeter for angular resolution. One notable
example is the ATLAS electromagnetic calorimeter~\cite{Sacco:2005atlas}, aimed at measuring the Higgs boson mass in the two-photon decay, where the photon direction in the pseudo-rapidity $\eta$ is obtained from a
straight-line fit through the shower barycentre in two positions in depth. The obtained angular resolution $\sigma_{\theta}$, where $\theta$ is the polar angle, is of the order of 50~mrad$/\sqrt{\text{E(GeV)}}$ at transverse energies between
25~GeV and 80~GeV. 

The calorimeter design of the SHiP experiment satisfies all the above-mentioned requirements while keeping overall dimensions, weight, and cost relatively small. 

The design, still under optimization and informed by the prototype beam test described in this paper, consists of an integrated electromagnetic (ECAL) and hadronic (HCAL) system with segmented sampling calorimeters~\cite{Climescu:2026det}.
The ECAL section consists of a longitudinally segmented lead (or iron) sampling calorimeter with a total
sampling depth of 20~X$_0$. The absorber plates are 0.5~X$_0$ thick, i.e., 0.28~cm (0.3~X$_0$ thick for the iron version) thus leaving
space for 40 (60) sampling layers. Most sampling layers are equipped with scintillating plastic bars read out by WLS fibers with a modest spatial segmentation (1 to 6~cm). The scintillator planes are $\sim$1~cm thick.
Three sampling layers, each with a thickness of $\sim$1~cm, are equipped with high-resolution
detectors providing a spatial resolution of~200~$\mu$m. They are located at a depth of 3~X$_0$
and at around the shower maximum in order to accurately measure the barycentres of the transverse
shower profile. The shower direction is determined from the three measurements of the shower 
barycentre at different depths. For the high-resolution layers, the technology has still to be defined.

To increase the lever arm for the angular measurement, the calorimeter can be mechanically
split in two parts in the longitudinal direction with an air gap of $\sim$1~m between the two parts.
In Ref. \cite{Bonivento:2018eqn},   it was shown, using the GEANT4-based simulation package of SHiP, FairSHiP, that with such a design it is possible to achieve an angular resolution of 16~mrad$/\sqrt{\text{E(GeV)}}$, with an energy resolution  $\sigma_E/E$ of 15\%/$\sqrt{\text{E(GeV)}}$, which corresponds to a mass resolution of 15~MeV for a  200~MeV ALP mass, with the dominant contribution given by the angular resolution.

Recent studies with a full simulation of the SHiP ECAL show how these capabilities enter the physics program. In these studies, the decay vertex of an ALP decaying to two photons is reconstructed from the two shower directions. This reconstruction was used to evaluate the sensitivity to long-lived particles produced in the cascades in the target~\cite{Climescu:2026esp}. After a discovery, the reconstructed energy and transverse decay position of a few diphoton events would be sufficient to distinguish between different production mechanisms of such a particle~\cite{Climescu:2026kqg}.

The HCAL section uses the same technology but with coarser granularity, i.e., $\sim$1~$\lambda_I$-thick absorber layers.
The total depth of ECAL and HCAL is about 7~$\lambda_I$, enough to keep pion punchthrough, the limiting factor in muon-to-pion identification, below 0.5\%.

This paper describes the beam test of a prototype of this system performed in May 2025. It evaluates the detector's required performance in areas such as shower energy reconstruction, transverse and longitudinal distributions, angular resolution, and particle identification.

%% file: sections/prototype.tex
\section{The calorimeter prototype and the test beam}
\label{sec:proto}

A beam test was performed in May 2025 at the H8 line of the CERN SPS using a prototype of the SHiP electromagnetic calorimeter (ECAL) followed by a prototype of the SHiP hadronic calorimeter (HCAL). 

\subsection{Electromagnetic calorimeter prototype}
\label{subsec:ecal_prototype}

\begin{figure}[ht!]
\centering
\includegraphics[width=\columnwidth]{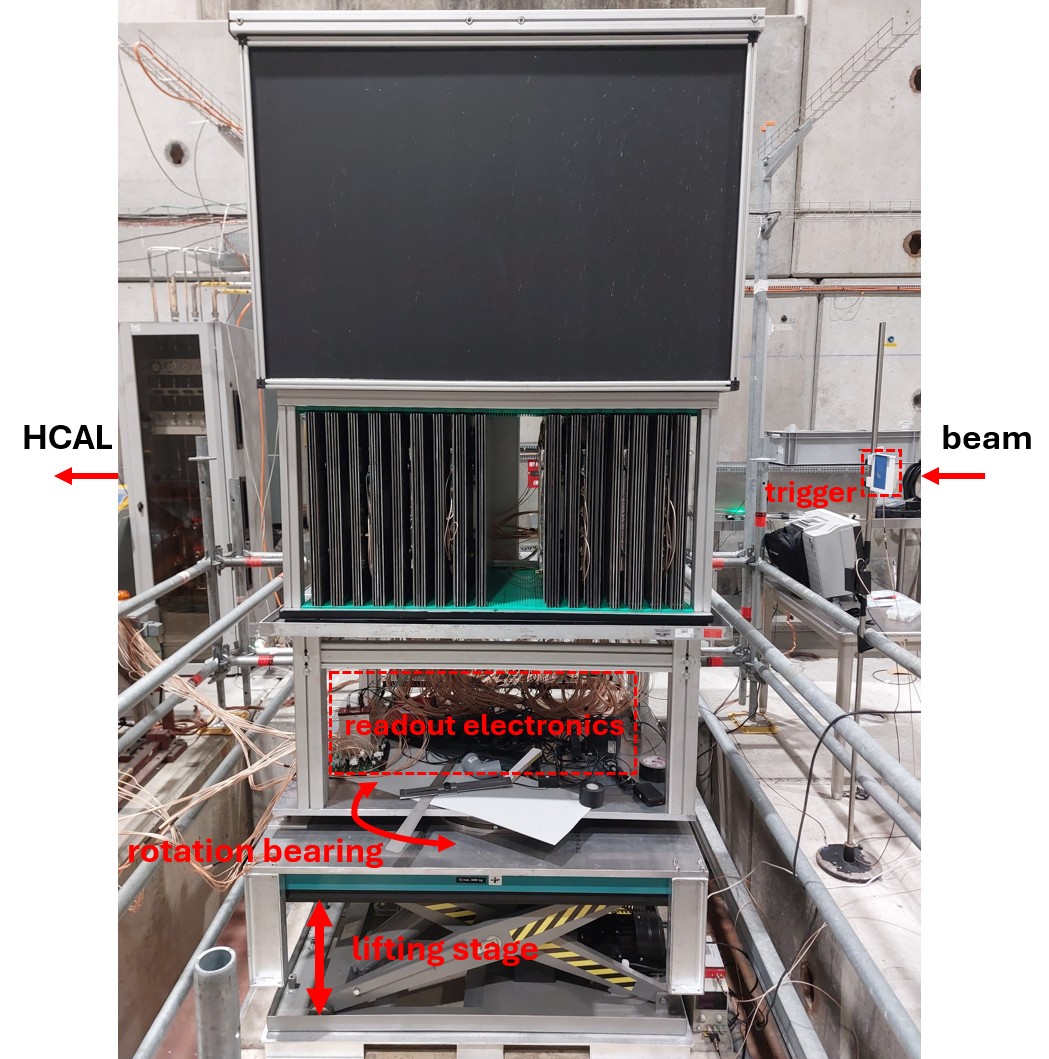}
\caption[ECAL prototype mounted at the SPS test beam.]{The ECAL prototype mounted in its dark box at the SPS test beam. The beam enters from the right and passes through the trigger scintillator before reaching the ECAL; the HCAL is located downstream to the left. The readout electronics are mounted below the detector, which is installed on a rotation bearing and lifting stage.}
\label{fig:ECAL}
\centering
\end{figure}

The ECAL prototype, shown in Fig.~\ref{fig:ECAL}, allows for a great deal of flexibility in the layout: The iron absorber layers can be inserted into the prototypes at almost any position, as can the scintillator layers, which are mounted on absorber plates. 
In the setup reported here, the prototype contained 17 active layers and 16 iron absorbers, alternately \qtylist{2.0;2.4}{cm} thick, corresponding to a total depth of approximately \qty{20}{\Xzero}. The layers were distributed over a length of about \qty{112}{cm}, with a \qty{17}{cm} gap between layers 8 and 9. 
The ECAL prototype was housed in a dark box mounted on a rotation bearing, which allowed the beam incidence angle to be varied, and on a lifting stage, which allowed the detector height to be adjusted for different beam positions and vertical scans.

\begin{figure}[ht!]
\centering
\includegraphics[width=\columnwidth]{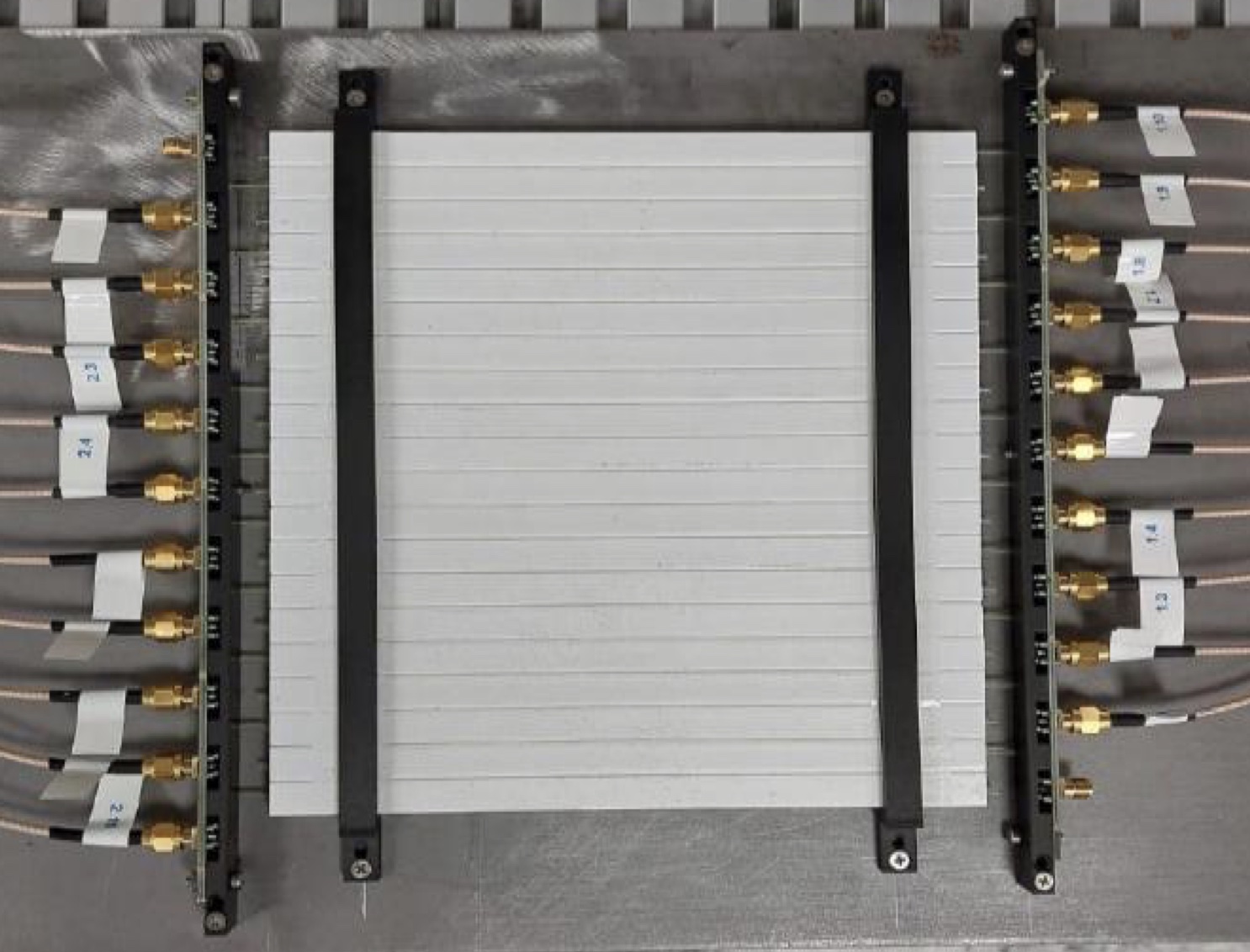}
\caption{Detector layer with \qtyproduct{1x1x20}{cm^3} scintillator bars. The bars are read out alternately on one side.}
\label{fig:small_bar}
\centering
\end{figure}

The ECAL prototype combined two types of scintillator layers, alternating in depth. Nine layers were instrumented with \qtyproduct{1x1}{cm^2} coextruded scintillator bars~\cite{FNAL}, referred to as thin bar layers. Each bar was \qty{20}{cm} long and made from coextruded polystyrene with a central Kuraray YS-2 WLS fibre~\cite{wls}. The fibres were read out on one side with SiPMs~\cite{SiPM_1} of \qtyproduct{1.3x1.3}{mm^2}. All thin bars were oriented vertically. An example layer is shown in Fig.~\ref{fig:small_bar}.

\begin{figure}[ht!]
\centering
\includegraphics[width=\columnwidth]{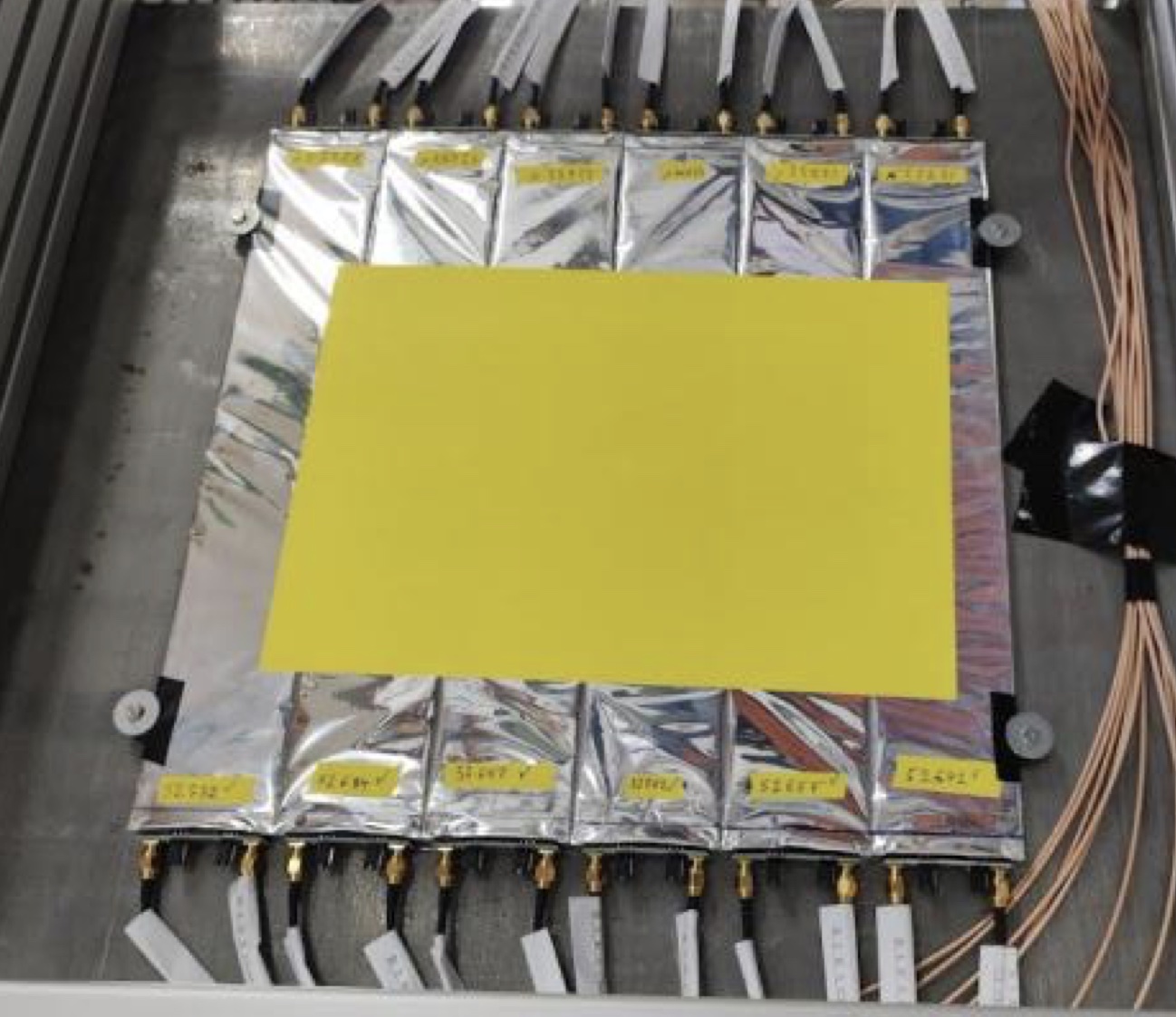}
\caption{Detector layer with \qtyproduct{1x6x36}{cm^3} scintillator bars. }
\label{fig:wide_bars}
\centering
\end{figure}

The other eight layers used \qtyproduct{1x6}{cm^2} scintillator bars with a length of \qty{36}{cm} and are referred to as wide bar layers. The bars were made from Eljen EJ200 scintillator~\cite{eljen} and contained two of the aforementioned WLS fibres, which were coupled to larger \qtyproduct{6x6}{mm^2} SiPMs~\cite{SiPM_2} on both ends of the bars. The wide-bar layers were oriented alternately in the horizontal and vertical directions. An example layer is shown in Fig.~\ref{fig:wide_bars}.

During angular scans, the ECAL was rotated to vary the beam incidence angle. The individual layers were shifted horizontally in increments of the bar pitch so that the shower remained centered in the active area and the layer alignment was preserved. A lifting stage was used to position the prototype at the required beam height and for vertical scans. This procedure enabled direction reconstruction measurements up to approximately \ang{7.5}.

\subsection{Hadronic calorimeter prototype}
\label{subsec:article_hcal_prototype}

\begin{figure}[ht!]
\centering
\includegraphics[width=\columnwidth]{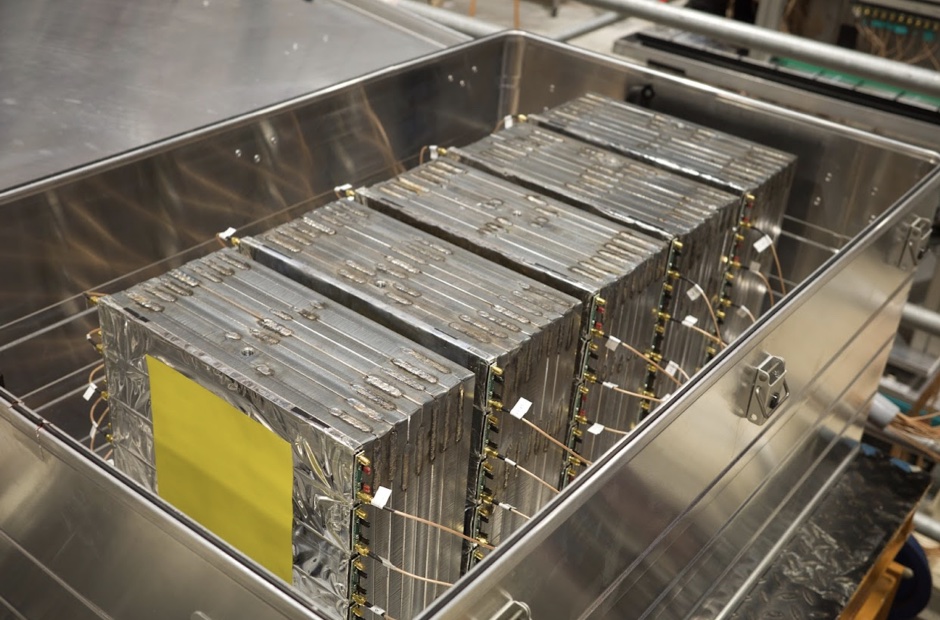}
\caption{The HCAL prototype with the beam coming from the top right.}
\label{fig:HCAL}
\centering
\end{figure}

The HCAL, shown in Fig.~\ref{fig:HCAL}, consisted of five active layers, each preceded by a \qty{16}{cm} iron absorber, corresponding to a total depth of approximately \qty{5}{\lambda}. The active elements were the same \qtyproduct{1x6}{cm^2} wide scintillator bars used in the ECAL, with all layers oriented horizontally.

The HCAL was installed in a separate dark box \qty{119}{cm} downstream of the ECAL. It was mounted on a lifting table to permit vertical scans for muon calibration, but it had no rotation or layer-displacement mechanism.

\subsection{Readout and trigger}
\label{subsec:readout}

The readout used a CAEN FERS system. Four DT5202 frontend modules served the ECAL: three for the thin-bar layers and one for the wide-bar layers. A fifth DT5202 front\-end module read out the HCAL. Each module provided 64 channels with separate high- and low-gain readout paths. A DT5215 concentrator aggregated the frontend data and synchronized the modules.

An external trigger was distributed through the front\-end modules in a daisy chain, ensuring a common trigger signal and synchronous readout. The trigger was timed to arrive before the detector signals so that the peak-sensing circuit could record the integrated signal within the selected window.

\subsection{Beam line and data taking}
\label{sec:setup}

The SPS H8 beam line~\cite{h8} provides secondary and tertiary beams produced by \qty{400}{GeV} protons. The beam composition estimates supplied by the beam experts are summarised in Table~\ref{tab:beam_comp}.

\renewcommand{\arraystretch}{1.2}
\begin{table}[ht!]
	\centering
        \caption{Approximate beam composition provided by the beam experts for electron-enriched and hadron-enriched settings. The entries give the estimated fractions of electrons, muons, and hadrons at each beam energy.}
	\begin{tabular}{lcccc}
		  Beam type & Energy (GeV) & e  & $\mu$ & h\\ \hline
         Electron   & 3  & 70\% & 0\% & 30\% \\
         & 5   & 70\% & 0\% & 30\% \\
         & 10  & 80\% & 0\% & 20\% \\
         & 20  & 80\% & 0\% & 20\% \\
         & 50  & 80\% & 0\% & 20\% \\
         & 100 & 40\% &40\% & 20\% \\
         & 240 & 40\% &50\% & 10\% \\
         \hline
         Hadron & 15  & 0\% &20\% & 80\% \\
         & 20  & 0\% &20\% & 80\% \\
         & 25  & 0\% &20\% & 80\% \\
         & 30  & 0\% &20\% & 80\% \\
         & 50  & 0\% &20\% & 80\% \\     
         & 100 & 0\% &40\% & 60\% \\
         & 180 & 0\% &10\% & 90\% \\
         & 240 & 0\% &10\% & 90\%  \\
         & 300 & 0\% &10\% & 90\%  \\
        \hline
	\end{tabular}
	\label{tab:beam_comp}
\end{table}
\renewcommand{\arraystretch}{1.0}

No additional particle-identification detectors were used upstream of the calorimeter system. Consequently, the beam composition in Table~\ref{tab:beam_comp} provides a reference for the average sample composition, but not a particle label for an individual event.

We took two sets of data: one with only the ECAL in the beam and another one with both the ECAL and HCAL in the beam. The ECAL-only setup was used to collect data at all available beam energies and incidence angles for the direction reconstruction (Sect.~\ref{sec:direction}). The combined setup was used at normal incidence for the energy measurement (Sect.~\ref{sec:energy}) and the particle identification (Sect.~\ref{sec:ana}), at the following energies:
\begin{itemize}
    \item 3, 5, 10, 20, 50, 100, 240, \SI{288}{\giga\electronvolt} for electron-enriched beams
    \item 15, 20, 25, 30, 50, 100, 180, 240 and \SI{300}{\giga\electronvolt} for hadron-enriched beams
    \item 15, 20, 25, 30, 50, 100, 160, 180, 240, \SI{300}{\giga\electronvolt} for muon-enriched beams
\end{itemize}
Both the ECAL and HCAL were scanned with a muon beam for calibration.

%% file: sections/data_processing.tex
\section{Signal calibration and saturation}
\label{sec:processing}

As a first step in the analysis, the raw ADC signals of all channels are calibrated to MIP units. Two effects then make the measured signal non-linear at high energy deposits: the finite number of SiPM microcells and the limited ADC range. This section describes the calibration and the two saturation effects. The analyses treat the saturation differently, as summarised in Sect.~\ref{subsec:sat_treatment}.

\subsection{Calibration}
\label{subsec:mipcalib}

Each channel is read out simultaneously on a high-gain (HG) and a low-gain (LG) branch of the DT5202, with an ADC range of 0--8000 counts. The pedestal offset of each branch is determined for all channels from dedicated pedestal runs.

For each channel, a separate inter-calibration factor between the two gains is derived by fitting the ratio HG/LG in the region where both branches are linear: 7000--7900~ADC counts for HG and above 100~ADC counts for LG, where LG is above pedestal and HG is not yet saturated. Below 7500~ADC counts in HG, the HG signal is used; above it, the LG signal scaled by this factor is used.

\begin{figure}[ht!]
\centering
\includegraphics[width=\columnwidth]{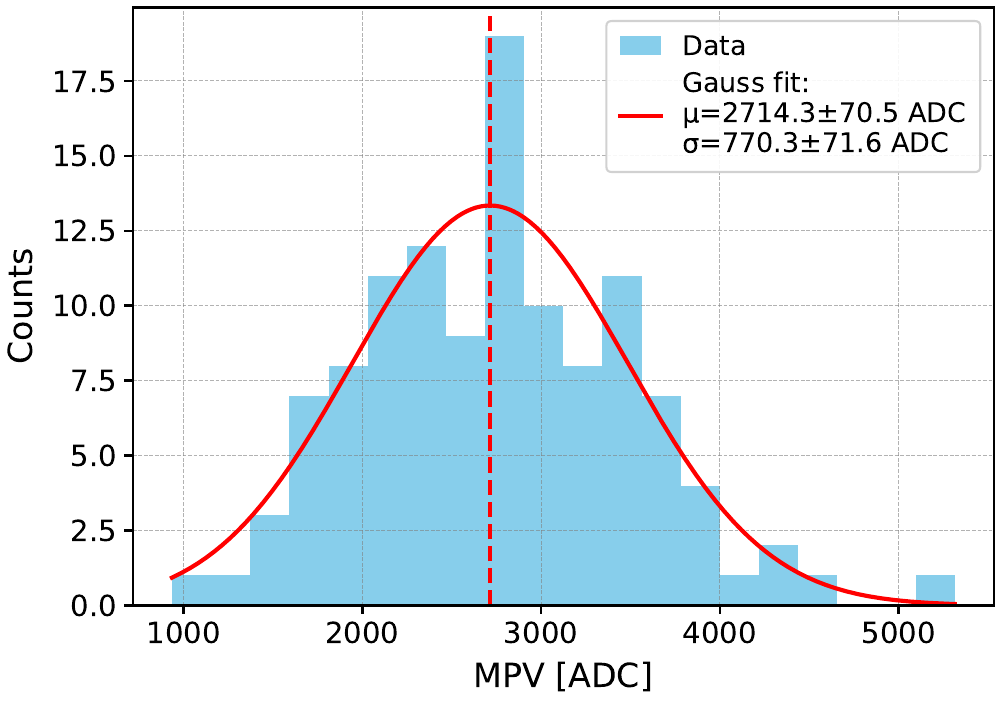}
\caption{Distribution of the most probable values of MIPs in the \qty{6}{cm} bar channels.}
\label{fig:mip_calib_wide}
\centering
\end{figure}

\begin{figure}[ht!]
\centering
\includegraphics[width=\columnwidth]{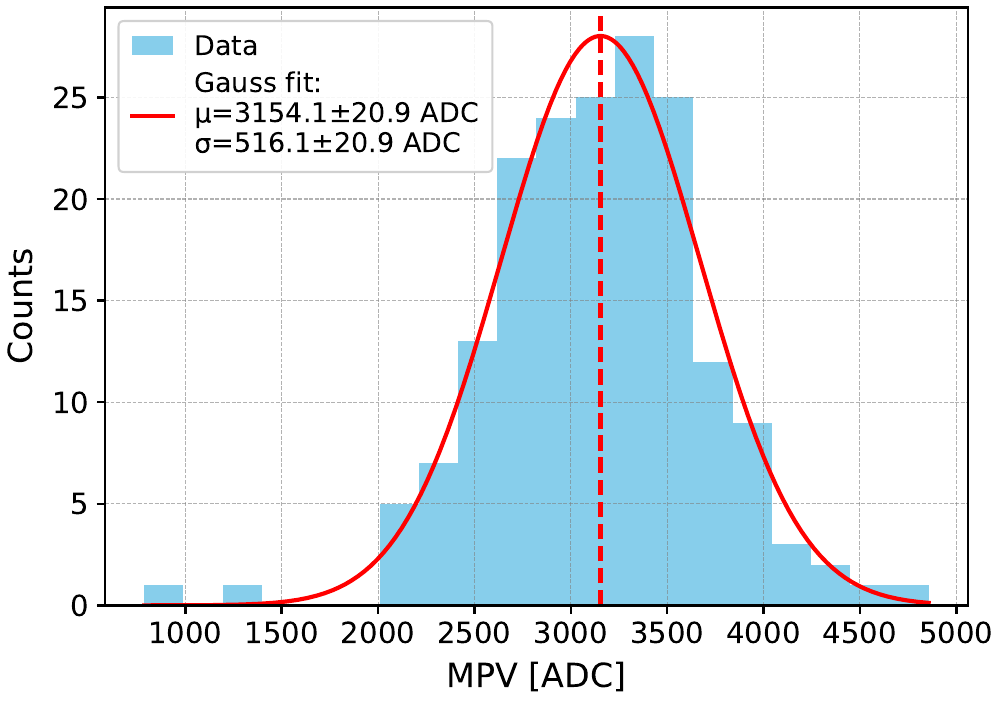}
\caption{Distribution of the most probable values of MIPs in the \qty{1}{cm} bar channels.}
\label{fig:mip_calib_thin}
\centering
\end{figure}

The ADC scale of each channel is then calibrated with minimum ionising particles (MIPs), using dedicated \qty{160}{GeV} muon runs. For each channel, the inter-calibrated ADC spectrum of muon candidates is fitted with a Landau distribution convolved with a Gaussian. The most probable value (MPV) of the fit is considered to be the signal of one MIP in that channel in ADC counts. This way all ADC counts can be converted into MIP units and accounts for the differences in bar geometry, light yield, SiPM type and gain setting between channels. The distributions of the MPVs over the channels are shown in Fig.~\ref{fig:mip_calib_wide} for the \qty{6}{cm} bars and in Fig.~\ref{fig:mip_calib_thin} for the \qty{1}{cm} bars.

The MIP calibration was measured in a different period from runs 301--308. For these runs, the muon MIP peaks are lower by \qty{2.7}{\%} in the HCAL and by \qty{1}{\%} in the wide-bar layers, and their signals are scaled up accordingly. Four channels did not work during the beam test: bar 18 of layer 13, bar 1 of layer 15 and bars 4 and 5 of layer 20. They are removed from both data and simulation.

\subsection{Saturation effects}
\label{subsec:saturation}

At high energy deposits, non-linearity of the response is observed due to the limited dynamic range of the SiPMs. When a large fraction of the microcells fire, additional photons can no longer be detected, and the signal grows more slowly than the deposited energy.

During the test beam, significant ADC saturation also occurred, especially in the wide bars. The resulting signal ceiling per channel is 33--142\,MIP in the thin bars, 19--62\,MIP in the wide bars and 19--44\,MIP in the HCAL (Sect.~\ref{subsec:digi_tuned}). A channel is flagged as ADC-saturated when its low-gain value exceeds 7990~ADC counts. The central channels of high-energy electromagnetic showers were frequently saturated, particularly in the wide-bar layers.

\subsection{Treatment of saturation in the analyses}
\label{subsec:sat_treatment}

The  analyses of this paper treat the two saturation effects differently, as summarised in Table~\ref{tab:sat_treatment}. For the particle identification, the data are not corrected. Both effects are modelled in the simulation (Sect.~\ref{subsec:digi_tuned}), and the resulting non-linear energy response is described at the level of the reconstructed energy (Sect.~\ref{subsec:calibration}). For the electromagnetic energy resolution, the ECAL signals are corrected cell by cell by inverting the saturation function of Eq.~\ref{eq:sat} (Sect.~\ref{subsec:resolution}). The direction reconstruction corrects the thin-bar signals with a pixel-occupancy model (Sect.~\ref{subsec:sipmsat}), treats ADC-saturated channels as lower limits in the shower fit, and uses its own simulation (Sect.~\ref{subsec:dir_sim}).

\renewcommand{\arraystretch}{1.2}
\begin{table}[ht!]
	\centering
	\caption{Treatment of the SiPM and ADC saturation in the different analyses.}
	\label{tab:sat_treatment}
	\small
	\setlength{\tabcolsep}{3pt}
\begin{tabular}{@{}>{\raggedright\arraybackslash}p{0.24\columnwidth}
                   >{\raggedright\arraybackslash}p{0.22\columnwidth}
                   >{\raggedright\arraybackslash}p{0.22\columnwidth}
                   >{\raggedright\arraybackslash}p{0.24\columnwidth}@{}}
		 & Energy measurement & Particle identification & Direction reconstruction \\ \hline
		SiPM saturation in data & Corrected for the resolution, inverse of Eq.~\ref{eq:sat} (Sect.~\ref{subsec:resolution}) & Not corrected & Corrected, pixel-occupancy model (Sect.~\ref{subsec:sipmsat}) \\*[3pt]
		ADC-saturated channels & Clipped value used & Clipped value used & Lower limits in the fit \\*[13pt]
		Simulation & Sect.~\ref{subsec:digi_tuned} & Sect.~\ref{subsec:digi_tuned} & Sect.~\ref{subsec:dir_sim} \\*[3pt]
		\hline
	\end{tabular}
\end{table}
\renewcommand{\arraystretch}{1.0}

%% file: sections/simulation.tex
\section{Simulation}
\label{sec:sim}

\subsection{Setup and samples}
\label{subsec:sim_setup}

\begin{figure*}[ht!]
\centering
\includegraphics[width=\textwidth]{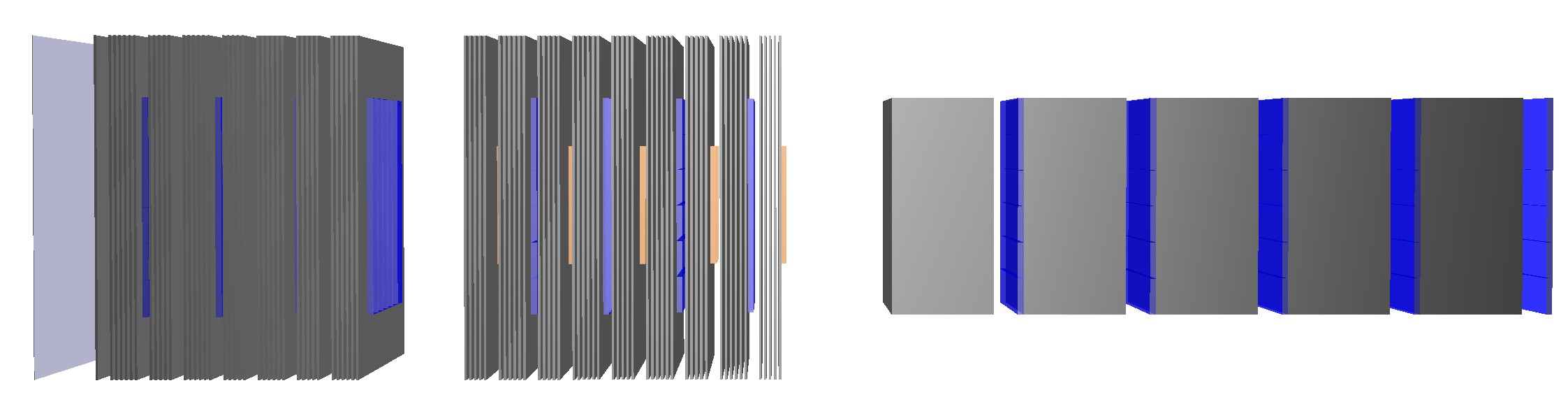}
\caption{Visualization of the full simulated setup in the $0^\circ$ configuration used for PID studies. On the left, the two ECAL sections are shown, with the HCAL placed downstream (right). Placed between the grey absorbers, the 6\,cm bars are shown in blue, while the 1\,cm bars are coloured orange. The distance between the ECAL and HCAL is reduced for illustration. The beam comes from the left.}
\label{fig:sim_setup}
\centering
\end{figure*}

The test-beam setup was reproduced in simulation with the \textsc{Geant4} toolkit~\cite{Agostinelli:2002hh}, using \textsc{DD4hep}~\cite{dd4hep} for geometry and material definitions. The particle gun was placed \qty{10}{m} upstream of the detector and generated single particles with a Gaussian vertex spread of $\sigma=\qty{5}{mm}$ in three dimensions. No smearing is applied to the particle energy or direction. For angled configurations, the beam direction and layer shifts were adjusted consistently with the physical setup. A visualization of the full simulated setup is shown in Fig.~\ref{fig:sim_setup}. The simulation reproduces each tested combination of particle type, energy, and incidence angle. To limit runtime and output volume at high energies, \num{10000} events are generated for each configuration.

For energy and particle identification studies, positrons, muons, and pions were simulated in the combined ECAL and HCAL setup at \qtylist{15;20;25;30;50;100;180;240;300}{GeV} with the FTFP\_BERT physics list. Additional samples are simulated at \qtylist{3;5;10}{GeV}. The positron samples are referred to as electrons below.

The raw simulation output is the true energy deposited in each scintillator bar. No full electronic readout chain was simulated. Instead, the deposits were digitised to reproduce the measured detector response. The digitisation used for the energy measurement and the particle identification is described below. The direction reconstruction uses a simpler digitisation of the thin-bar layers, described in Sect.~\ref{subsec:dir_sim}.

\subsection{Digitisation}
\label{subsec:digi_tuned}

For the energy measurement and the particle identification, the detector effects, including the SiPM saturation and the ADC range, are modelled in the simulation. The simulated energy deposits are digitised so that they reproduce the measured detector response. The steps listed in Table~\ref{tab:digitisation} are applied per cell, in the order shown, and are determined from data where possible.

\renewcommand{\arraystretch}{1.2}
\begin{table}[ht!]
	\centering
	\caption{Detector-response parameters applied to the simulated energy deposits, in order of application, with the measurements used to determine them.}
	\label{tab:digitisation}
	\small
\begin{tabular}{@{}>{\raggedright\arraybackslash}p{0.30\columnwidth}
                   >{\raggedright\arraybackslash}p{0.30\columnwidth}
                   >{\raggedright\arraybackslash}p{0.29\columnwidth}@{}}
		Step & Value & Determined from \\ \hline
		MIP scale & 0.94 & Muon MIP peak, data vs simulation \\*[13pt]
		Thin-bar PCB electronic crosstalk & 0.5\,\% per neighbour & Signal next to the hit bar for isolated muons \\*[13pt]
		Photostatistics & 35\,p.e./MIP (Poisson) [thin], 120\,p.e./MIP [wide] & Single-photoelectron spectra \\*[23pt]
		Hadron-shower signal scale & ECAL 0.875, HCAL 0.8 (pions only) & Template fit; clipped HCAL cells \\*[23pt]
		SiPM saturation & $N_\text{thin}=150$, $N_\text{wide}=45$, $N_\text{HCAL}=50$ MIP & Template fit \\*[13pt]
		Electronics clip & Per channel & Hit spectrum in electron runs \\*[23pt]
		Channel gain spread & 3\,\% & Per-channel muon MIP peaks \\*[13pt]
		\hline
	\end{tabular}
\end{table}
\renewcommand{\arraystretch}{1.0}

\begin{figure}[ht!]
\centering
\includegraphics[width=\columnwidth]{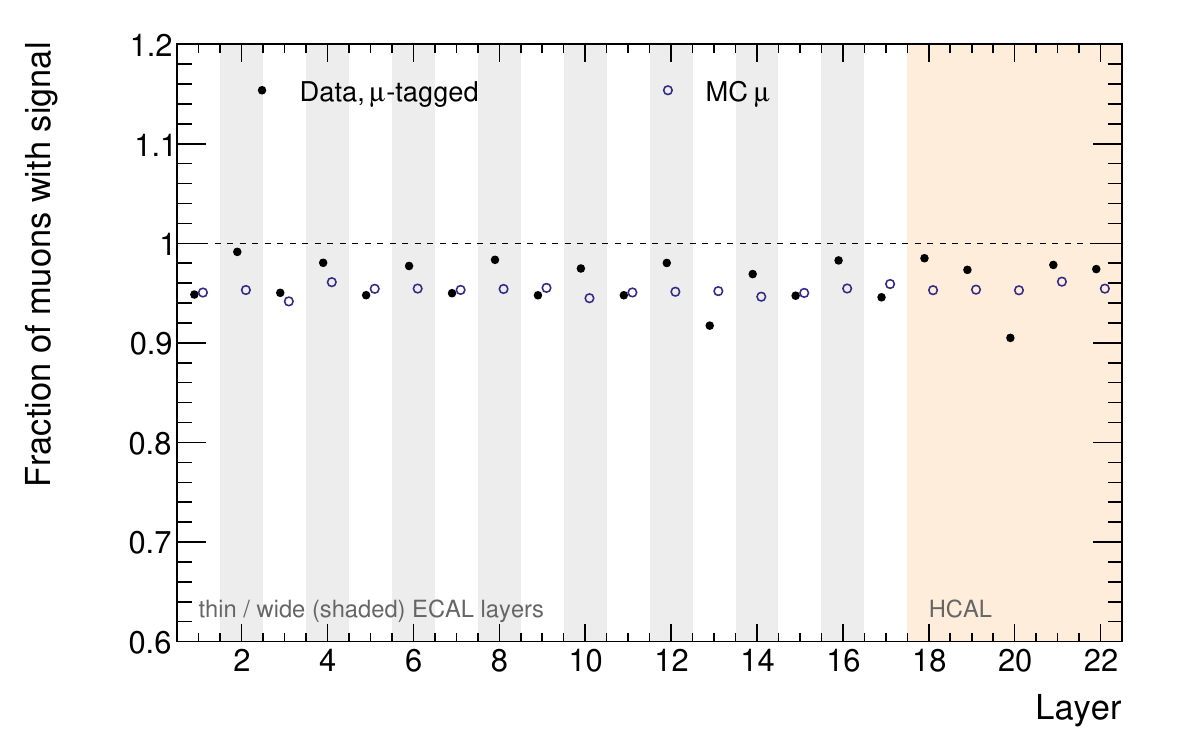}
\caption{Muon hit efficiency per layer in data and simulation.}
\label{fig:muon_validation}
\end{figure}

After scaling, the data-to-simulation ratio of the muon MIP peak is 0.998 when averaged over the layers. The muon hit efficiency per layer is compared in Fig.~\ref{fig:muon_validation}. It is about 0.94, 0.98 and 0.93 in the thin bars, wide bars and HCAL, respectively.

The simulation does not include Birks quenching in the scintillator. As a stand-in, the signals in the pion samples are scaled by 0.875 in the ECAL and 0.8 in the HCAL. The ECAL value is obtained from the template fit described in Sect.~\ref{subsec:templatefit}. The HCAL value is obtained from the fraction of late hadrons with at least three clipped HCAL cells, which is 20\,\% and 98\,\% in data, and 24\,\% and 97\,\% in simulation, at 100 and $300\,\text{GeV}$, respectively.

At high energy deposits, the SiPM response departs from linearity. These effects were studied in depth in Ref.~\cite{Climescu:2025kdj}. We model this departure with a single-parameter saturation function applied per cell:
\begin{equation}
  s(r;N) \;=\; N \left( 1 - e^{-r/N} \right),
  \label{eq:sat}
\end{equation}
where $r$ is the cell signal in MIP units before saturation, $s$ the saturated signal, and $N$ the asymptotic saturation level. The form has the correct limits: $s \to r$ for $r \ll N$ and $s \to N$ for $r \gg N$. One value of $N$ is used for each of the thin bars, wide bars and HCAL, and the same values are used at all energies.

The signal is then limited by the measured clip of each channel, which is 33--142\,MIP (median 51\,MIP) in the thin bars, 19--62\,MIP (median 31\,MIP) in the wide bars and 19--44\,MIP (median 31\,MIP) in the HCAL. For all but three wide-bar channels, the clip and not the SiPM saturation limits the simulated signal. In data, the cells are used as measured; wide-bar signals above 45\,MIP make up at most 0.1\,\% of the wide-bar hits. The clip is obtained from the $99.999\,\%$ quantile of the hit spectrum in the 100--$288\,\text{GeV}$ electron runs.

\subsection{Template fit and comparison with data}
\label{subsec:templatefit}

The saturation parameters are determined with a template fit of simulated distributions to data. Five observables are used: the thin-layer, wide-layer and HCAL energies, each divided by the beam energy; the ratio of the energy in layers 10--17 to that in layers 1--2; and the energy in layer~7 divided by the beam energy. For each data run, the distributions of these observables are fitted with a weighted sum of the simulated muon, electron and pion distributions. The three weights are the fractions of muons, electrons and pions in the run, and the same three weights are used for all five observables. The saturation parameters are scanned on a grid, with one set of values for all energies, and the set that gives the best fit to twelve runs, one at each beam energy, is adopted.

\begin{figure*}[ht!]
\centering
\subfloat[$20\,\text{GeV}$.]{%
\includegraphics[width=0.49\textwidth]{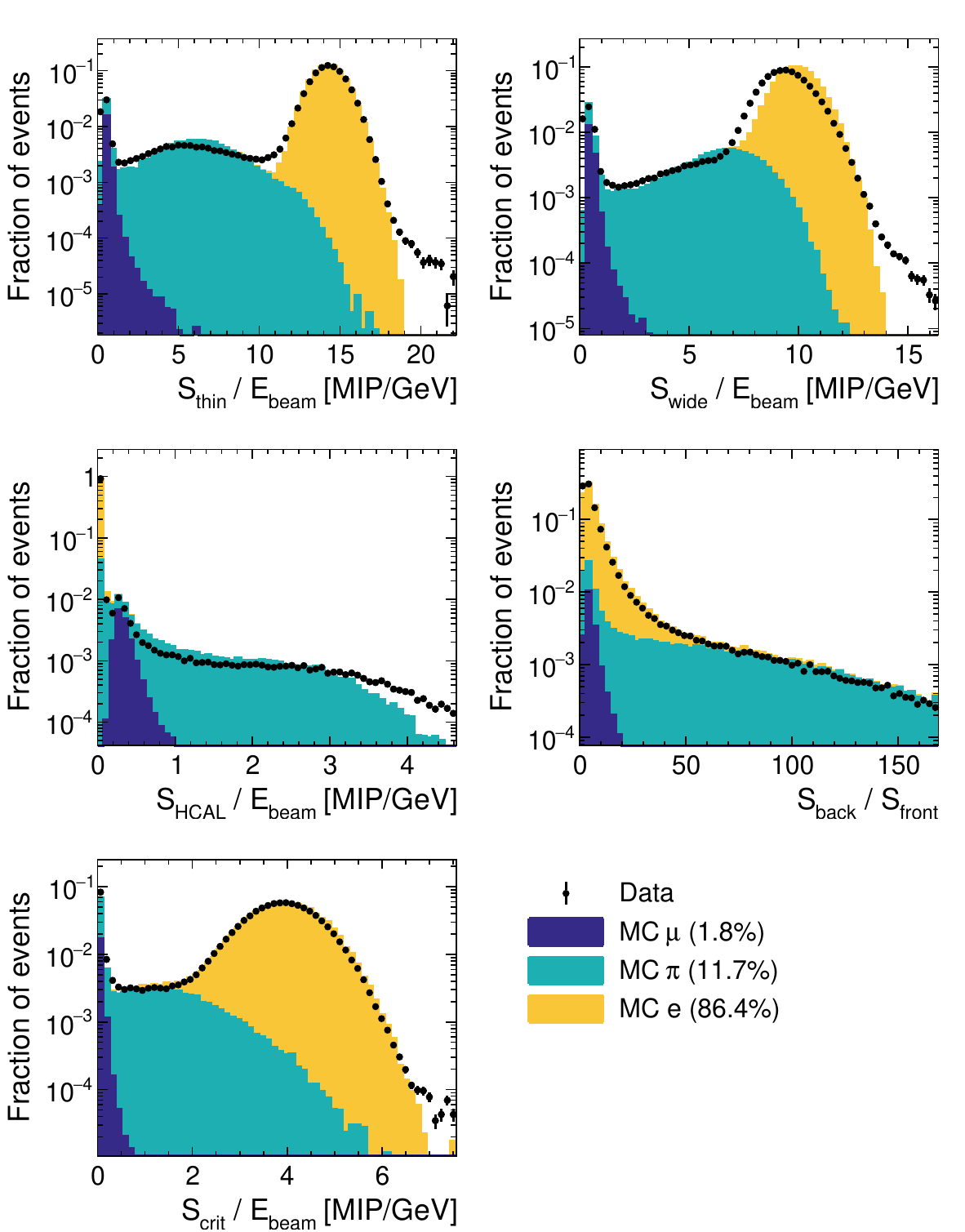}}
\hfill
\subfloat[$100\,\text{GeV}$.]{%
\includegraphics[width=0.49\textwidth]{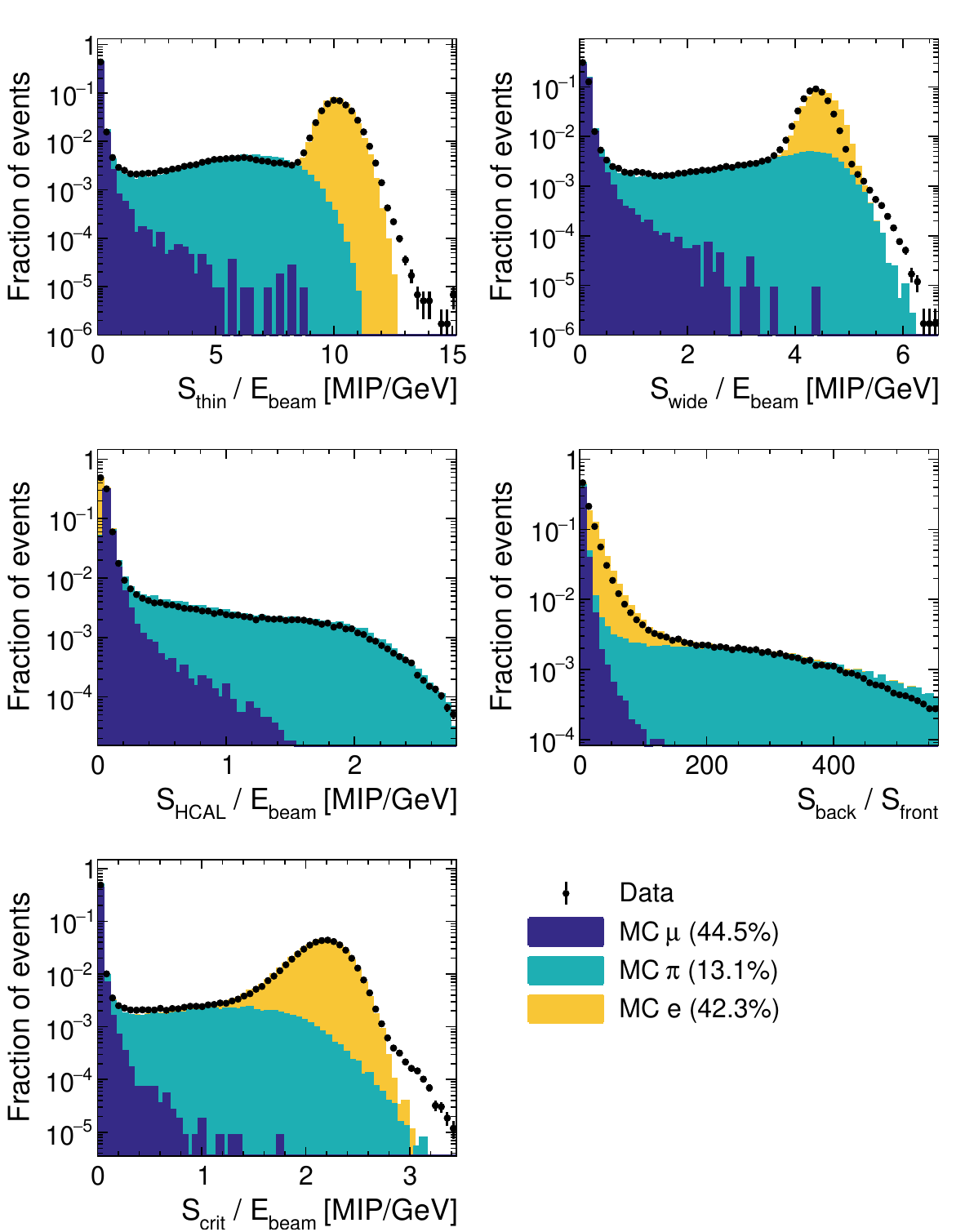}}
\caption{Template fits of the digitised simulation to data at 20 and $100\,\text{GeV}$. The data are compared with the stacked muon, pion and electron templates at the fitted fractions. $\text{S}_{\text{wide}}$, $\text{S}_{\text{thin}}$, $\text{S}_{\text{HCAL}}$ and $\text{S}_{\text{crit}}$, are the sum of energy depositions over all wide, thin, HCAL and critical (\#7, thin) scintillator layers respectively. Differences between MC and data result from residual mis-modelling of the SiPM saturation and remaining mismatches between Geant4 and data.}
\label{fig:template_fits}
\end{figure*}

The results at 20 and $100\,\text{GeV}$ are shown in Fig.~\ref{fig:template_fits}. Each panel shows the data together with the simulated distributions stacked at the fitted fractions. Where the stack follows the data, the simulation describes both the beam composition and the detector response for that observable.
The tuned simulation describes the main features of the data at all energies. The mean electron signal at $50\,\text{GeV}$ is about 18.3\,MIP/GeV and agrees between data and simulation to within 0.1\,\%. With about $10^5$ events per run, the statistical uncertainties are small, and the remaining differences come from the modelling, at the per-cent level.

Three differences between data and simulation remain. First, at 15–30 GeV, simulated pions deposit more energy in the thin ECAL layers than pions in data. A single hadron-shower scale cannot absorb this energy dependence. Second, the longitudinal energy profiles indicate that hadron showers in data start deeper and leak more at the back of the HCAL than predicted by FTFP\_BERT. Finally, the sharing of electron energy between thin and wide layers is broader in data (Fig.~\ref{fig:template_fits}), which points to differences in the shower start, such as additional upstream material.

%% file: sections/energy.tex
\section{Energy measurement}
\label{sec:energy}

The energy measurement uses the data taken with the combined ECAL and HCAL setup at normal incidence (Sect.~\ref{sec:setup}) and the simulation of Sect.~\ref{subsec:digi_tuned}. The event reconstruction and the energy calibration described here are also used for the particle identification of Sect.~\ref{sec:ana}.

\subsection{Event reconstruction}
\label{subsec:reconstruction}

Data and simulation are reconstructed in the same way, in three steps.
\begin{enumerate}
    \item Hits above 0.5\,MIP are kept. In each layer, hits in adjacent bars are grouped into clusters.
    \item The shower axis is reconstructed separately in three views: the horizontal ($x$) and vertical ($y$) projections of the ECAL, and the vertical projection of the HCAL.
    \item The shower consists of the clusters within a given distance of the axis: 30\,mm in the thin-bar layers, 60\,mm in the wide-bar layers and 1000\,mm in the HCAL, which therefore includes all HCAL clusters.
\end{enumerate}
Events with shower energy in fewer than three layers are not classified.

\subsection{Energy calibration}
\label{subsec:calibration}
The reconstructed energy is obtained from the shower signal in MIP units in three steps.

\textit{1. Conversion to GeV.} The signals are converted to GeV with scale factors determined from simulated events without saturation, so that the scale itself is linear. For electromagnetic showers, the factor is 0.0317\,GeV/MIP for both thin and wide layers, which have the same sampling fraction. For hadronic showers, the ECAL energy on this scale is multiplied by a relative weight of 1.616, which corresponds to 0.0512\,GeV/MIP, and the HCAL signal is converted with 0.333\,GeV/MIP. The result is referred to below as the linear calibration scale.

\textit{2. Saturated response.} With saturation included, the signal on the linear calibration scale no longer grows in proportion to the beam energy. This response is described by the mean reconstructed energy $\mu$, i.e.\ the peak position of a Gaussian fit to the reconstructed-energy distribution, as a function of the beam energy $E$:

\begin{equation}
  \mu(E) = A + B\,E^{p},
  \label{eq:response}
\end{equation}
with $E$ in GeV, fitted to the peaks of the tuned simulation. One function is fitted for each of electrons, early hadrons and late hadrons, which are defined in Sect.~\ref{subsec:cutpid}, and the parameters are listed in Table~\ref{tab:response}.

\textit{3. Inversion.} Inverting these functions gives, for each event, an energy that is corrected for the saturation non-linearity, in data and in simulation. This corrected energy is used for the energy scale, the linearity (Sect.~\ref{subsec:linearity}) and the ECAL energy fraction in the particle identification (Sect.~\ref{subsec:cutpid}). The resolution is evaluated on the linear calibration scale, as explained in Sect.~\ref{subsec:resolution}.

\begin{table}[ht!]
	\centering
	\caption{Parameters of the response curves of Eq.~\ref{eq:response}.}
	\label{tab:response}
	\begin{tabular}{lccc}
		Sample & $A$ & $B$ & $p$ \\ \hline
Electrons (ECAL) & $-9.87$ & 5.63 & 0.496 \\
Early hadrons    & $-5.92$ & 1.80 & 0.802 \\
Late hadrons     & $-22.0$ & 9.10 & 0.484 \\
		\hline
	\end{tabular}
\end{table}

\subsection{Energy linearity}
\label{subsec:linearity}

The linearity and resolution of the ECAL are measured with electrons, selected with the cut-based identification of Sect.~\ref{subsec:cutpid}. The \SI{288}{\giga\electronvolt} electron-beam run contains about 95\,\% hadrons and is excluded.

The linearity is defined as the calibrated peak position divided by the beam energy. For electrons, the simulation is linear within $\pm1.5\,\%$ from 15 to \SI{300}{\giga\electronvolt}, and the data within 2.5\,\% from 20 to \SI{240}{\giga\electronvolt}. At 3--\SI{10}{\giga\electronvolt}, the data are 6--21\,\% high. An additive term tuned \textit{in situ} on the data brings these points to within 3\,\%.

\subsection{Electromagnetic energy resolution}
\label{subsec:resolution}

For the resolution, the ECAL signals are corrected cell by cell for the SiPM saturation before the shower energy is summed. The correction inverts the saturation function of Eq.~\ref{eq:sat},
\begin{equation}
  r = -N \ln\!\left(1 - \frac{s}{N}\right),
  \label{eq:desat}
\end{equation}
with the physical saturation levels of $N = 76$\,MIP for the thin bars and $N = 119$\,MIP for the wide bars. They differ from the effective values in Table~\ref{tab:digitisation}, which are tuned in the template fit of Sect.~\ref{subsec:templatefit}. To keep the inversion finite, signals are capped at $0.95\,N$ before it is applied. This cap is never reached in the wide bars, whose signals stay below about $0.5\,N$. The same correction is applied to the digitised simulation. This desaturation improves the measured resolution considerably compared with the uncorrected signals.

The peak of each energy distribution is fitted with an iterative Gaussian, using a window from $-1.5\,\sigma$ to $+2.5\,\sigma$ around the peak. The resolution is defined as $\sigma/\mu$ on the linear calibration scale, since inverting the response curves of Sect.~\ref{subsec:calibration} would turn the saturation into a large constant term. The remaining saturation compresses the signal, so $\sigma/\mu$ underestimates the energy resolution at high energies; this does not affect the particle identification or the direction reconstruction.

The function
\begin{equation}
  \frac{\sigma}{E} = \frac{a}{\sqrt{E}} \oplus \frac{b}{E} \oplus c,
  \label{eq:resolution}
\end{equation}
with $E$ in GeV, is fitted to both data and simulation. A relative systematic uncertainty of 2\,\% is added to every point, as the statistical uncertainties of about $10^{-4}$ are below the modelling precision.

\begin{figure}[ht!]
\centering
\includegraphics[width=\columnwidth]{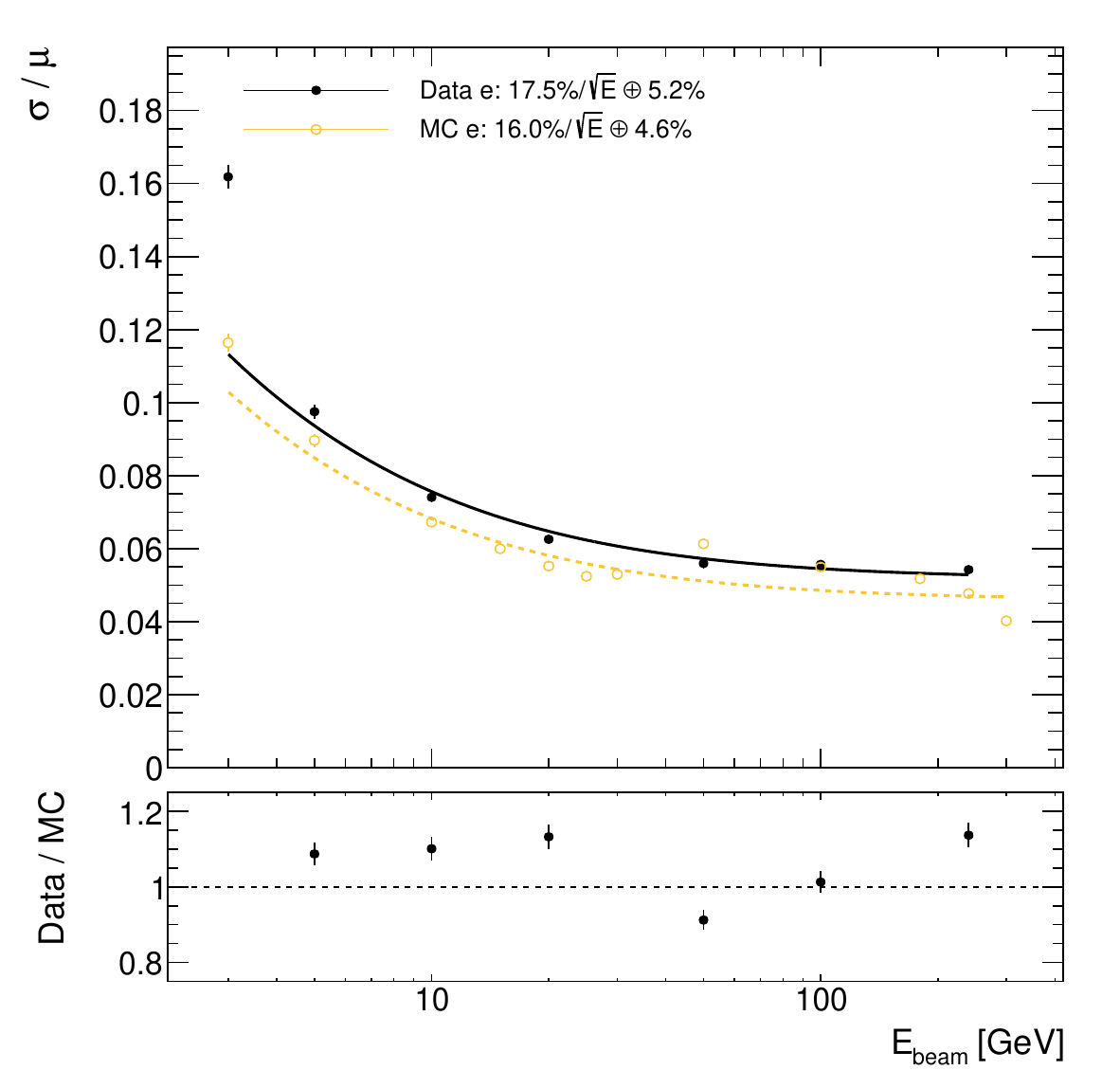}
\caption{ECAL energy resolution for selected electrons in data and simulation after the cell-level SiPM desaturation, with the fits of Eq.~\ref{eq:resolution} and the data-to-simulation ratio, where $\mu$ is the mean reconstructed energy.}
\label{fig:ECALres}
\centering
\end{figure}

Fig.~\ref{fig:ECALres} shows the ECAL energy resolution for selected electrons. To avoid truncating the peak, the PID is re-applied with the ECAL energy-fraction threshold lowered to 0.4. The fits give $17.5\,\%/\sqrt{E} \oplus 5.2\,\%$ in data and $16.0\,\%/\sqrt{E} \oplus 4.6\,\%$ in simulation, with a negligible noise term $b$. The simulation is fitted from 3 to \SI{300}{\giga\electronvolt}. In data, the \SI{3}{\giga\electronvolt} point is shown but not fitted, because its peak has a tail up to about twice the beam energy that the simulation does not reproduce, and the highest electron-beam energy is \SI{240}{\giga\electronvolt}.

For reference, the simulated ECAL without saturation gives $19.2\,\%/\sqrt{E} \oplus 0.6\,\%$.

The hadronic energy resolution, measured with late hadrons and without desaturation, is $121\,\%/\sqrt{E} \oplus 16.5\,\%$ in data and $114\,\%/\sqrt{E} \oplus 14.3\,\%$ in simulation.

%% file: sections/analysis.tex
\section{Particle identification}
\label{sec:ana}

Each event of the combined ECAL and HCAL data is classified as a muon, an electron, or a hadron. The analysis uses the event reconstruction and the energy calibration of Sect.~\ref{sec:energy} and the simulation of Sect.~\ref{subsec:digi_tuned}. The PID uses a cut-based selection and boosted decision trees in parallel.

\subsection{Cut-based identification}
\label{subsec:cutpid}

The cut-based selection uses the ECAL and HCAL energies, each divided by the nominal beam energy in place of the momentum measurement that the spectrometer would provide, and the ratio of the energies in the back and front layers of the ECAL. The ECAL energy is corrected for the saturated response by inverting Eq.~\ref{eq:response}, while the HCAL energy is taken on the linear calibration scale. Internally, hadrons are divided into {\em late} hadrons, which are MIP-like in the ECAL and shower in the HCAL, and {\em early} hadrons. The two are merged in the PID results.

The cuts are optimised separately at each simulated energy using even-numbered simulated events, and are evaluated on odd-numbered events. The figure of merit is the mean F1 score of muons, electrons and pions with equal class fractions, so that the cuts do not depend on the beam composition. At energies without simulation, the cuts are interpolated in $\log E$.

\begin{figure*}[ht!]
\centering
\subfloat[\SI{20}{\giga\electronvolt}.]{%
\includegraphics[width=\textwidth]{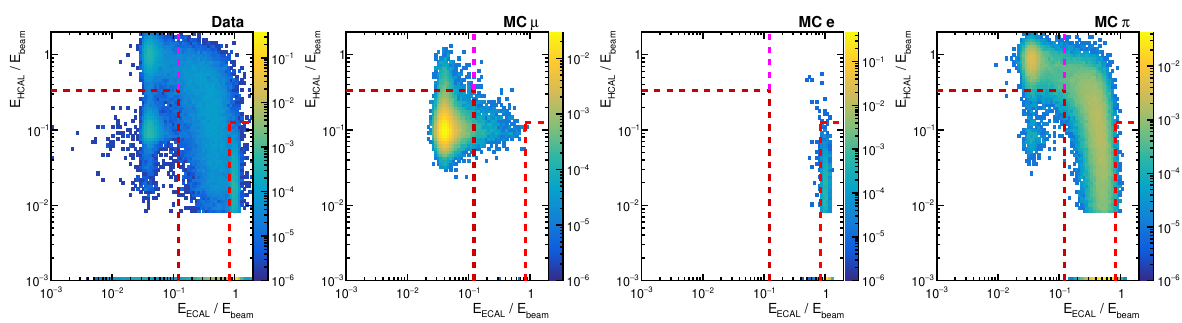}}
\hfill
\subfloat[\SI{100}{\giga\electronvolt}.]{%
\includegraphics[width=\textwidth]{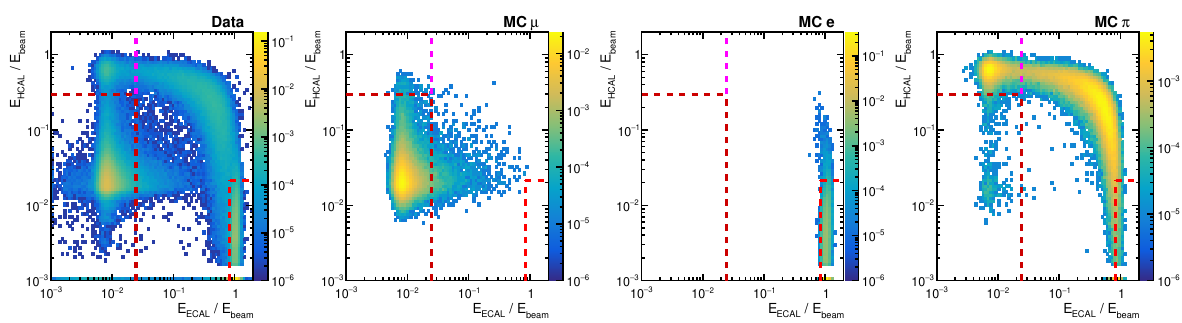}}
\caption{HCAL vs. ECAL energy fractions in electron-beam data and of simulated muons, electrons and pions at 20 and \SI{100}{\giga\electronvolt}, on logarithmic axes, with the selection boundaries. See text for details over the regions.}
\label{fig:ECALvsHCAL}
\end{figure*}

The events are first classified in the ECAL--HCAL plane, shown in Fig.~\ref{fig:ECALvsHCAL} at 20 and \SI{100}{\giga\electronvolt}. 
The following conditions are checked in order:
\begin{itemize}
    \item Muons have an ECAL signal below 60\,MIP and an HCAL signal above 2\,MIP and below an absolute limit. The lower limit removes low-energy pions that stop in the ECAL and leave no HCAL signal, whereas every simulated muon deposits at least about 4\,MIP in the HCAL; it keeps 99.9\,\% of the simulated muons and does not change the performance from 15 to \SI{300}{\giga\electronvolt}. The upper limit is taken from the simulated muon signal and is 17.6, 20.1, 22.3, 23.1, 64.7, 89.0, 114, 132 and 148\,MIP at 15, 20, 25, 30, 50, 100, 180, 240 and \SI{300}{\giga\electronvolt}, respectively.
    \item Electrons have an ECAL energy fraction above 0.81--0.86 and an HCAL energy fraction below 0.12 at \SI{15}{\giga\electronvolt}, falling to 0.02--0.03 at and above \SI{100}{\giga\electronvolt}.
    \item Late hadrons are the remaining events with an ECAL signal below 60\,MIP.
    \item Early hadrons are all other events.
\end{itemize}

The ratio of the energy deposited in the back of the ECAL to that in layers 1--3 is then used to reassign electron candidates with deep showers to the early-hadron class; events are moved only in this direction. The back window and the cut on the ratio are optimised at each energy together with the other cuts: the back window starts between layers 6 and 9 and ends at layer 17, and the cut rises from 11.7 at \SI{3}{\giga\electronvolt} to 121.5 at \SI{180}{\giga\electronvolt}. These windows differ from the fixed ones used in the template fit of Sect.~\ref{subsec:templatefit}. This step is used from 3 to \SI{180}{\giga\electronvolt}. It brings no gain at 240 and \SI{300}{\giga\electronvolt}, where it is switched off. The energy deposited in layer~7 was also studied, but it does not improve the separation and is not used.

Two effects limit this simple classification. Muons at high energy can radiate bremsstrahlung photons and leave hadron-like HCAL signals. Charged pions can also make charge-exchange interactions with nucleons, yielding electromagnetic showers.

\subsection{Boosted decision trees}
\label{subsec:bdt}

The boosted decision trees use the signal of all 242 channels and the ECAL and HCAL signal sums. All hits are included, not only those in the shower window, and the inputs are defined identically in data and simulation. One classifier is trained at each simulated energy to separate muons, electrons and hadrons. Each uses 300 trees of depth 6 with a learning rate of 0.1, and is trained on even-numbered simulated events with equal class weights. Odd-numbered events are used for evaluation. As for the cut-based selection, untagged events are excluded.

\input{sections/PID_results}

%% file: sections/PID_results.tex
\subsection{Performance in simulation}
\label{subsec:pid_results}

No particle tag is available in the beam data, so the identification efficiencies and purities are evaluated with simulated events that were not used for the cut optimisation or for training. The results are then checked against the data.

The performance of the cut-based selection is summarised in Table~\ref{tab:pid_performance}. From 15 to \SI{300}{\giga\electronvolt}, its efficiencies are 93.6--98.1\,\% for muons, 98.6--99.5\,\% for electrons and 96.7--98.6\,\% for pions. The muon efficiency of the cut-based selection falls at high energy because radiative muons leave hadron-like HCAL signals. At lower energies, the cut-based selection identifies only 87\,\% and 83\,\% of the pions at 3 and \SI{5}{\giga\electronvolt}; most of the others are tagged as muons. From 3 to \SI{300}{\giga\electronvolt}, the boosted decision trees reach efficiencies of 99.5--99.8\,\% for muons, 99.8--99.9\,\% for electrons and 98.5--99.3\,\% for pions.

\begin{table}[ht!]
	\centering
	\caption{Efficiency $\varepsilon$, purity $P$ and mean F1 score of the cut-based selection for simulated events with equal class fractions.}
	\label{tab:pid_performance}
	\small
	\setlength{\tabcolsep}{3pt}
	\begin{tabular}{cccccccc}
		$E$ (GeV) & $\varepsilon_\mu$ & $\varepsilon_e$ & $\varepsilon_\pi$ & $P_\mu$ & $P_e$ & $P_\pi$ & F1 \\ \hline
		15 & 0.981 & 0.992 & 0.967 & 0.975 & 0.993 & 0.973 & 0.980 \\
		50 & 0.981 & 0.991 & 0.977 & 0.992 & 0.985 & 0.973 & 0.983 \\
		100 & 0.972 & 0.986 & 0.976 & 0.994 & 0.982 & 0.959 & 0.978 \\
		300 & 0.936 & 0.993 & 0.986 & 0.995 & 0.992 & 0.932 & 0.972 \\
		\hline
	\end{tabular}
\end{table}

\subsection{Application to data and beam composition}
\label{subsec:composition}

The tagged-class fractions in data and in the simulated mixture agree within a few per cent at every energy from \SI{15}{\giga\electronvolt} upwards. The two PID methods give the same tag for 96--98\,\% of the events in the electron and hadron runs from \SI{20}{\giga\electronvolt} upwards, and for 94--97\,\% in the muon runs from \SI{50}{\giga\electronvolt} upwards. The agreement is lower in the 3--\SI{10}{\giga\electronvolt} electron runs, at 91--96\,\%, where the boosted decision trees tag fewer events as muons and more as hadrons.

The largest differences between the two methods are found in muon runs at low energy. At 15--\SI{30}{\giga\electronvolt}, the per-event agreement is 79--94\,\%. Data muons carry more off-track hits than simulated muons, and these are read by the channel-level classifier as hadronic activity. The cut-based selection is not sensitive to this mismodelling. At high energy, the boosted decision trees recover radiative muons, which the cut-based selection partly tags as hadrons. In the \SI{180}{\giga\electronvolt} muon run, they tag 99\,\% of the events as muons, compared with 95\,\% for the cut-based selection. After the correction for the response in simulation described below, both methods give 99\,\%.

The beam composition of each run is estimated in three ways. For the two PID methods, the tag fractions $t$ are corrected for misidentification. With $R_{ij}$ the probability that a simulated particle of type $j$ is tagged as type $i$, evaluated at the same beam energy on the simulated events not used for the optimisation or training, the fractions $f$ are obtained by solving $t = R f$. These fractions refer to tagged events. Events with too few layers with shower energy for a PID decision are not tagged. They make up less than 3\,\% of the events in most runs, but up to 20\,\% in the 3 and \SI{5}{\giga\electronvolt} electron runs and up to 42\,\% in the 15--\SI{50}{\giga\electronvolt} muon runs. The third estimate is the template fit of Sect.~\ref{subsec:templatefit}, which uses all events of a run. The saturation parameters are tuned on twelve runs, one at each beam energy. The other runs, i.e.\ the hadron runs at 20, 50, 100 and \SI{240}{\giga\electronvolt} and all muon runs, are fitted with the final parameters without entering the tune. The three estimates share the same simulation but are otherwise independent.

\begin{figure*}[tp]
\centering
\includegraphics[width=\textwidth]{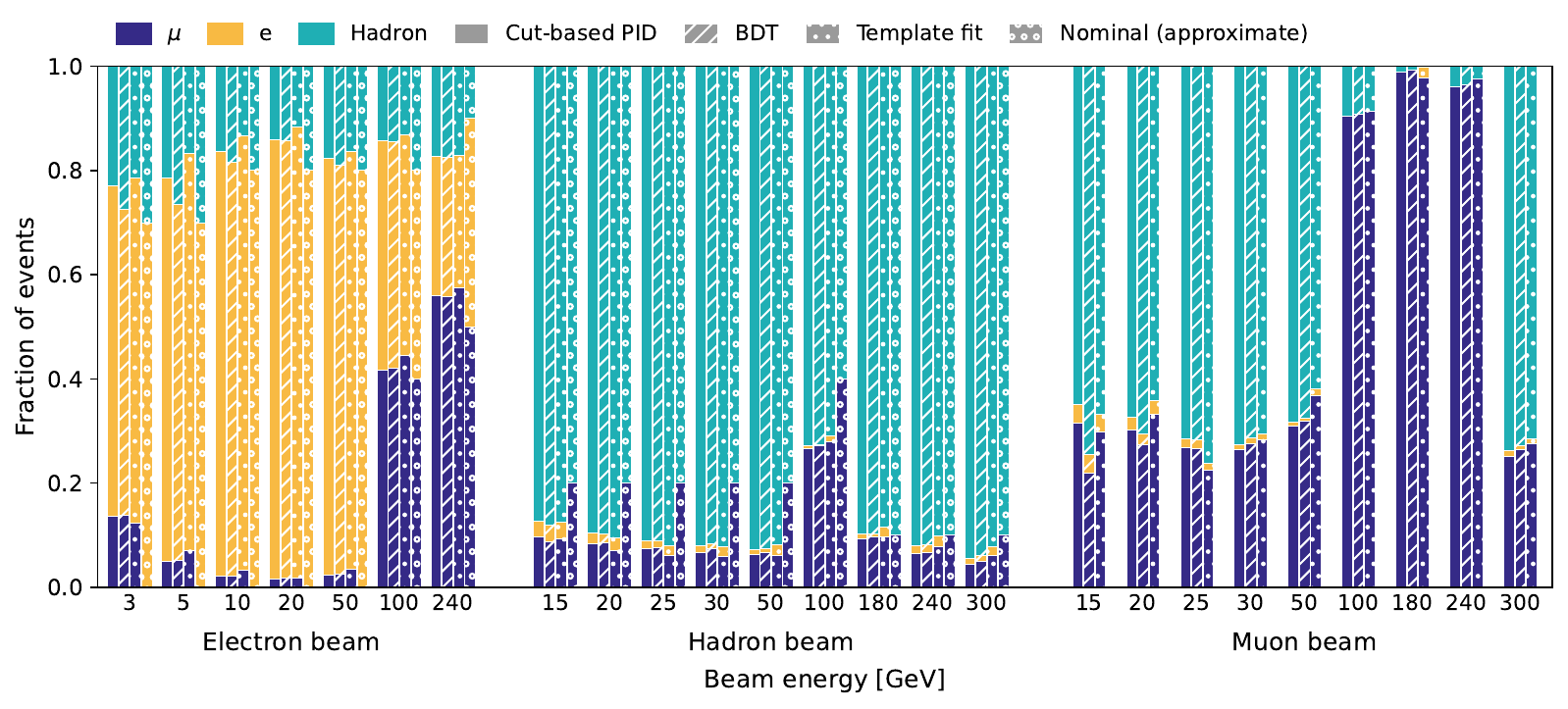}
\caption{Beam composition of the electron, hadron and muon runs. At each beam energy, the bars show the fractions of muons (dark blue), electrons (orange) and hadrons (teal) from the cut-based selection (solid) and the boosted decision trees (hatched), both corrected for their response in simulation, and from the template fit (dotted). The circles show the approximate composition expected by the beam experts, which is not available for the muon beam. The PID fractions refer to tagged events.}
\label{fig:composition}
\end{figure*}

Fig.~\ref{fig:composition} compares the three estimates with each other and, for the electron and hadron beams, with the approximate composition expected by the beam experts (Table~\ref{tab:beam_comp}). In the hadron runs, the three methods agree within about 2 percentage points for every fraction. In the electron runs, they agree within 3 points on the muon fraction at every energy, and within about 5 points on the electron and hadron fractions from \SI{10}{\giga\electronvolt} upwards. At 3 and \SI{5}{\giga\electronvolt}, the spread reaches 8--10 points, with the boosted decision trees giving the largest and the template fit the smallest hadron fraction. In the muon runs, the methods agree within about 6 points on the muon fraction, except at \SI{15}{\giga\electronvolt}, where the boosted decision trees give 22\,\% compared with 30--32\,\% for the other two methods, as expected from the off-track hits discussed above. The template fits of the 15--\SI{50}{\giga\electronvolt} muon runs are poor ($\chi^2/\mathrm{ndf} > 100$), because 14--42\,\% of the events in these runs carry little or no signal. The simulation contains no such events, so the fit assigns them to one of the three classes, whereas the PID fractions leave them out.

The electron runs up to \SI{50}{\giga\electronvolt} contain 12--27\,\% hadrons, close to the expected 20--30\,\%, and an unexpected muon component that falls from 12--14\,\% at \SI{3}{\giga\electronvolt} to 2--3\,\% from 10 to \SI{50}{\giga\electronvolt}. At \SI{100}{\giga\electronvolt}, the measured composition matches the expected one, with 42--45\,\% muons and 42--44\,\% electrons. At \SI{240}{\giga\electronvolt}, the muon fraction is higher than expected (56--58\,\% compared with 50\,\%) and the electron fraction lower (25--27\,\% compared with 40\,\%). In the hadron runs, the hadron fraction is 87--94\,\%, except at \SI{100}{\giga\electronvolt}, where it is 71--73\,\%. The muon fraction is about half the expected 20\,\% from 15 to \SI{50}{\giga\electronvolt}, 27--28\,\% compared with 40\,\% at \SI{100}{\giga\electronvolt}, and matches the expected 10\,\% from 180 to \SI{300}{\giga\electronvolt}. A small electron component of 1--3\,\% is found at every energy. Of the muon runs, only those at 100, 180 and \SI{240}{\giga\electronvolt} are close to pure muon beams, with 90--99\,\% muons. The 15--\SI{50}{\giga\electronvolt} and \SI{300}{\giga\electronvolt} muon runs contain 62--76\,\% hadrons.

%% file: sections/pointing.tex
\section{Shower direction reconstruction}
\label{sec:direction}

Direction reconstruction is a central requirement for the SHiP ECAL.
Earlier studies of this calorimeter concept are described in Refs.~\cite{Delogu,Ritter,phd_ritter}.

This analysis has its own data set, saturation treatment and simulation, which are described in this section.

\subsection{Data set and shower selection}
\label{subsec:direction_selection}

The analysis uses the data set taken with the ECAL alone, at all available beam energies and incidence angles (Sect.~\ref{sec:setup}). Events with an electromagnetic shower in the ECAL are selected in a similar way to the electron selection of Sect.~\ref{subsec:cutpid}, using the ECAL information only, since the HCAL was not yet installed when these data were taken.

\subsection{Saturation corrections}
\label{subsec:sipmsat}

The SiPM saturation (Sect.~\ref{subsec:saturation}) is corrected in the data after calibration. The procedure follows the finite-pixel model described in Ref.~\cite{Ahnen:2015hda}.

First, the ADC signal is converted to the number of fired pixels, $N_\text{fired}$, using the single-photoelectron response of the SiPM. The true number of incident photoelectrons, $N_\gamma$, is then estimated by inverting the Poisson occupancy relation, which gives
\begin{equation}
  N_\gamma = -N_\text{tot}\ln\!\left(
  1 - \frac{N_\text{fired}}{N_\text{tot}}\right).
  \label{eq:sipm_data_correction}
\end{equation}
Here, $N_\text{tot}$ is the total number of SiPM microcells. For the thin bar readout, the mean conversion factor is approximately $35\,\text{p.e./MIP}$, obtained from single-photoelectron spectra. The corrected signal is converted back to MIP units using the corresponding photoelectron yield.

To account for the uncertainty introduced by the correction, an additional Gaussian uncertainty is assigned to each corrected cell:
\begin{equation}
  \sigma_\text{sat} = \epsilon_\text{sat}
  (c_\text{sat}-1)S, \qquad \epsilon_\text{sat}=0.1,
  \label{eq:data_saturation_uncertainty}
\end{equation}
where $S$ is the corrected signal in MIP units and $c_\text{sat} = S/S_\text{meas}$ is the ratio of the corrected to the measured signal. This uncertainty is small for unsaturated signals and grows with the size of the correction.

The ADC saturation cannot be corrected in this way. Once a channel is flagged as ADC-saturated (Sect.~\ref{subsec:saturation}), its recorded value is treated as a lower bound on the deposited energy in the shower fit described below.

\subsection{Global shower fit}
\label{subsec:showerfit}

Since the thin-bar layers provide position information in only one projection, the reconstruction is performed in the horizontal plane. The shower axis is parameterised by its slope $\theta$ and intercept at the front face of the calorimeter $x_0$.

The direction is not obtained from a straight-line fit through the shower barycentres of the individual layers (see Ref.~\cite{Bonivento:2018eqn}). With a bar pitch of 1\,cm, the barycentre of a narrow electromagnetic shower is pulled towards the centre of the bar with the largest signal, and it is biased when the central channels are clipped by the ADC saturation. Instead, the direction reconstruction uses the calibrated signals in the thin-bar layers and performs one simultaneous fit to the longitudinal and transverse shower development. The longitudinal energy profile is described by the Longo--Sestili parametrisation~\cite{Longo}. The transverse profile in layer $\ell$ is represented by a Gaussian core and a Lorentzian tail. Their common width is fitted independently in each layer, while the shower centre is constrained to the global straight-line axis
\begin{equation}
	x_\ell = x_0 + \theta z_\ell,
\end{equation}
where $z_\ell$ is the longitudinal position of the layer. The fitted intercept $x_0$ and slope $\theta$ are the quantities used to determine the shower position and direction.

\begin{figure}[ht!]
\includegraphics[width=\columnwidth]{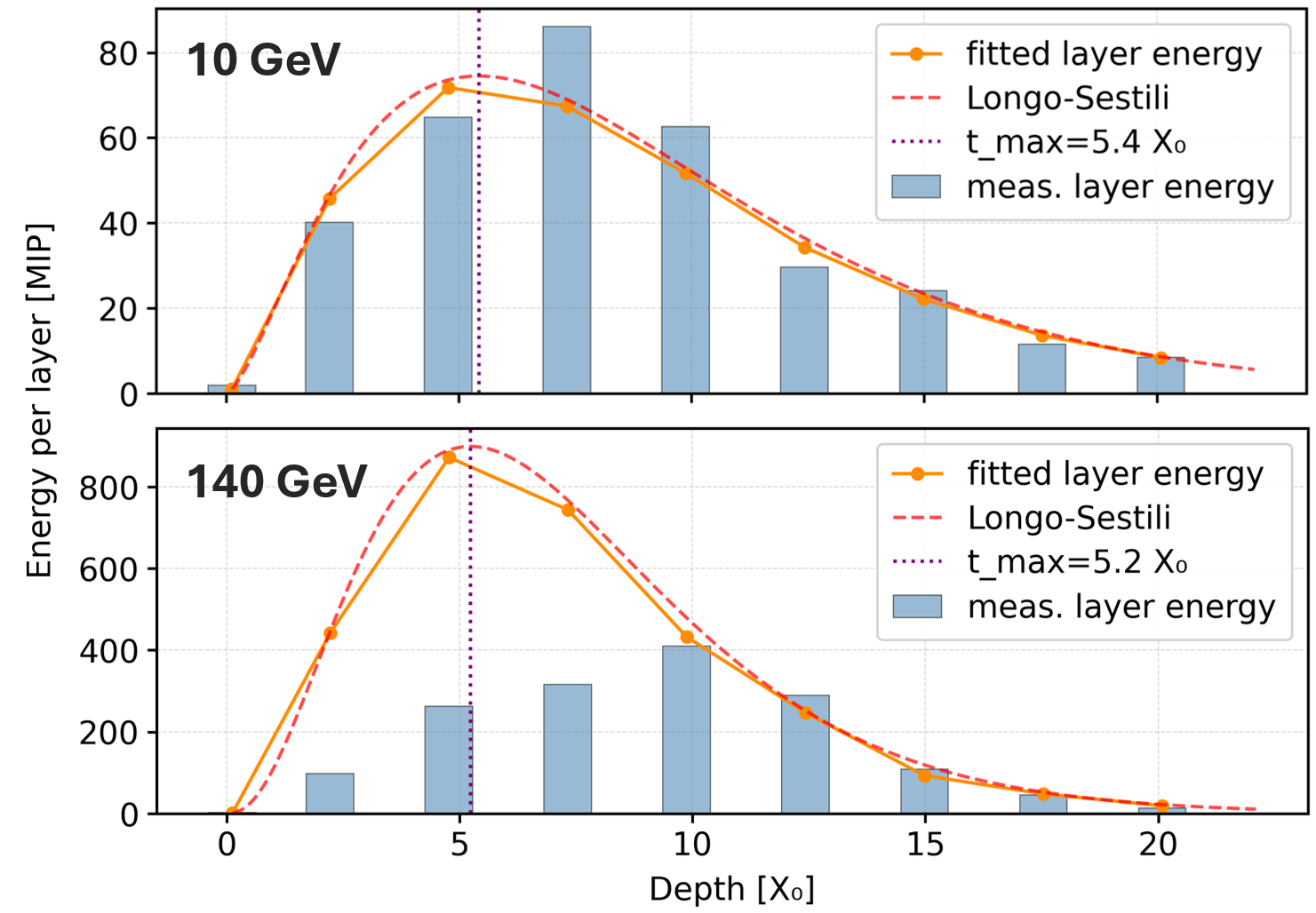}
\caption[Comparison of unsaturated and saturated shower fits.]{Comparison of the global shower fit for an unsaturated $10\,\text{GeV}$ electron event (top) and a saturated $140\,\text{GeV}$ electron event (bottom). Although the saturated event has clipped central channels, the fit reconstructs a physically consistent shower profile using the remaining tail information and the longitudinal constraints.}
\label{fig:ECALsat_compare}
\end{figure}

The fit is designed to recover the shower core when the central channels are clipped by ADC saturation. Unsaturated channel signals enter a least-squares term, while the measured layer sums constrain the longitudinal normalisation. Saturated channels are treated as lower limits so the fit uses the unsaturated shower tails and the longitudinal profile to infer the information lost in the saturated core. The function includes regularisation terms that suppress unphysical longitudinal shapes and abrupt changes of the transverse width between neighboring layers. Fig.~\ref{fig:ECALsat_compare} compares an unsaturated $10\,\text{GeV}$ electron event with a saturated $140\,\text{GeV}$ event.

\subsection{Simulation and validation with test-beam data}
\label{subsec:dir_sim}
For this analysis, the simulated energy deposits of Sect.~\ref{subsec:sim_setup} are converted to the MIP scale with a simulation-internal muon calibration. A mock digitisation then reproduces the dominant detector effects measured in the prototype. The pedestal noise is modelled after the physical prototype and SiPM pixel saturation in the thin bars is modelled as the inverse of the correction of Eq.~\ref{eq:sipm_data_correction}, with $35\,\text{p.e./MIP}$ being the experimentally determined photoelectron yield for the thin bars. An ADC overflow is applied at 60\,MIPs for the thin bars. This threshold is derived from the observed overflows in the test beam data.

The validation compares key observables between the simulated and test-beam data to ensure that the detector response and shower development are accurately reproduced.

The thin-bar simulation is validated against test-beam data at $0^\circ$ incidence for beam energies of $3$, $20$, $100$, and $240\,\text{GeV}$. The same runs and event selections are used in both samples. The comparison includes the normalised energy deposits in the individual layers, the reconstructed shower maximum from the Longo--Sestili fit and the total energy sum.

The layer-energy distributions and shower-maximum distributions agree well between simulation and data, indicating that the longitudinal shower development and the dominant detector effects are reproduced. The simulation gives a systematically higher total energy sum than the test-beam data, which is attributed to the simplified saturation implementation and is treated as a scaling discrepancy rather than evidence of a mismatch in the shower model. Small high-energy tails in the data are consistent with preshowering in upstream beam-line material, while low-energy deposits in some layers are consistent with residual muon and hadron contamination in the shower sample; neither effect is included in the simulation.

\subsection{Angular resolution}
\label{subsec:angular}

\begin{figure*}[ht!]
\centering
\subfloat[Simulation.]{%
\includegraphics[width=0.49\textwidth]{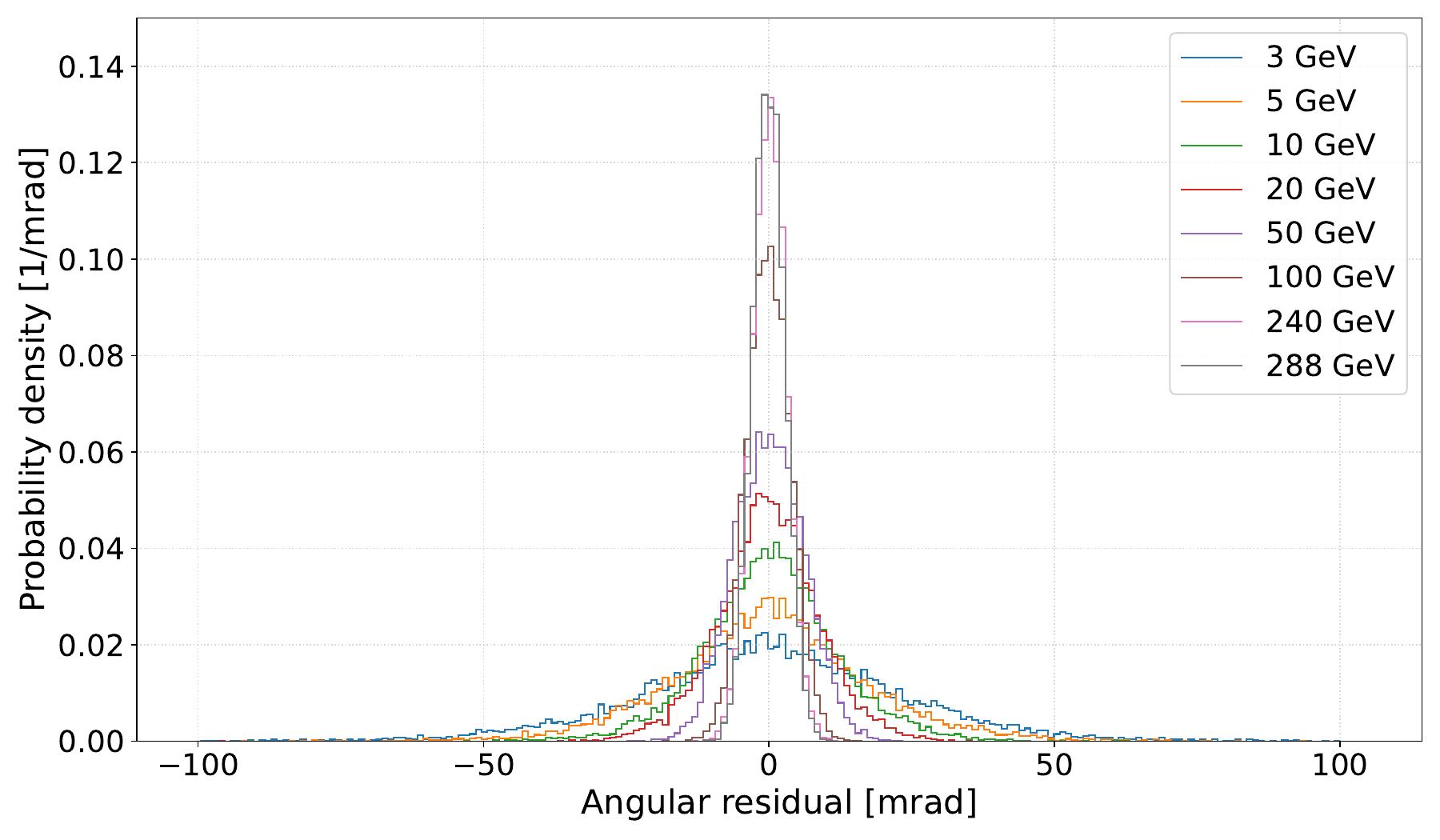}}
\hfill
\subfloat[Test-beam data.]{%
\includegraphics[width=0.49\textwidth]{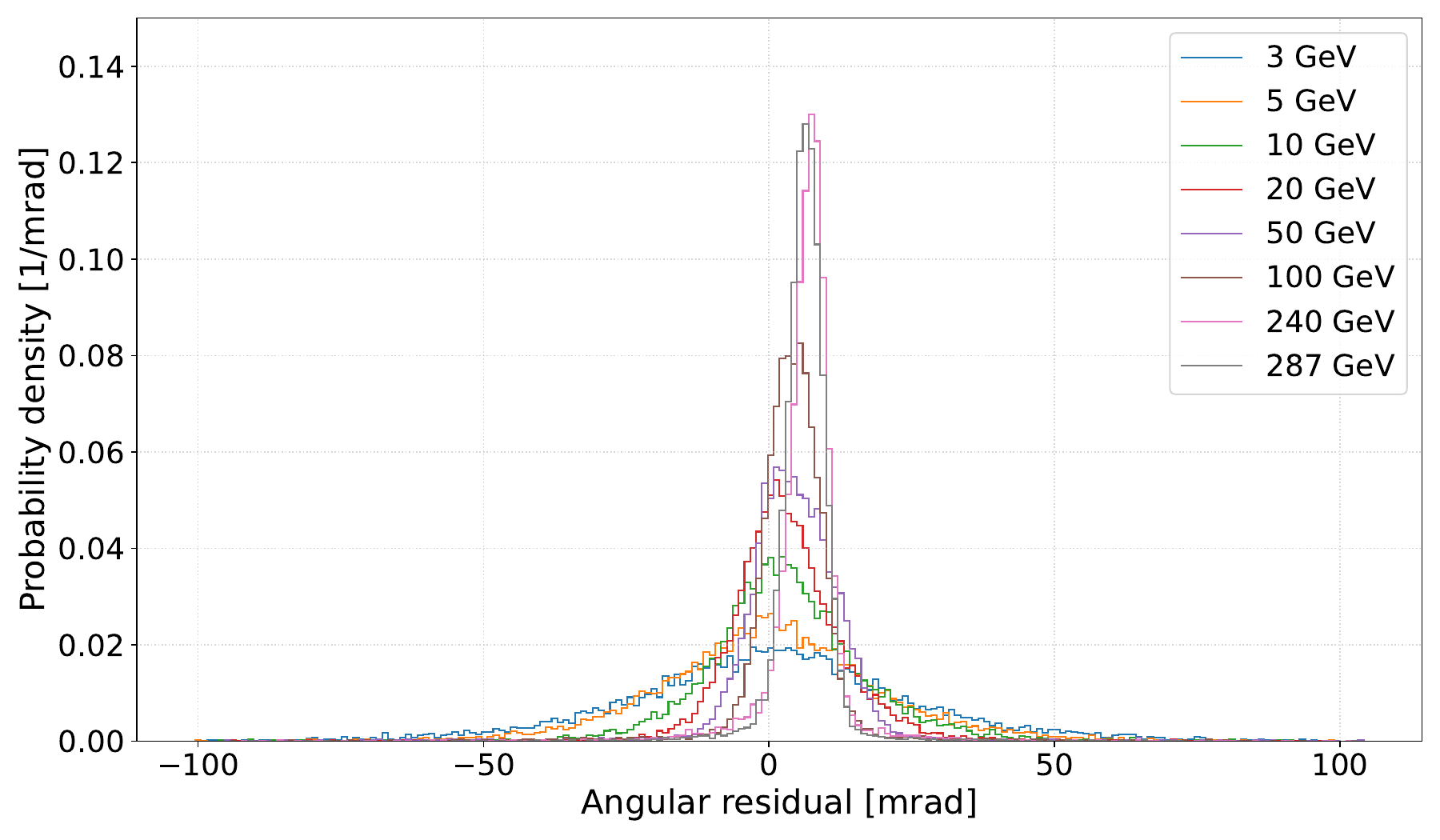}}
\caption[Angular residual distributions at $0^\circ$.]{Angular residual distributions at $0^\circ$ incidence for simulation (left) and test-beam data (right), at all beam energies from 3 to $288\,\text{GeV}$. The distributions narrow with increasing energy. They are centred around zero in simulation, while the test-beam distributions are offset by the alignment of the prototype.}
\label{fig:angle_residuals_0deg}
\end{figure*}

The angular residual distributions at $0^\circ$ incidence are shown in
Fig.~\ref{fig:angle_residuals_0deg} for all beam energies. In both
simulation and test-beam data, the angular resolution improves with the beam
energy. The simulation distributions remain centered around zero at all
energies, whereas the centers of the test-beam distributions drift towards
positive residuals with increasing energy. This offset, which is also present at non-zero incidence angles, is due to the alignment of the prototype and does not affect the resolution, which is evaluated around the mean of each distribution.

To reduce the influence of extreme outliers while retaining sensitivity to the spread beyond the Gaussian core, the angular resolution is expressed as the $3\sigma$-truncated RMS. For each angle distribution, the mean and sample standard deviation $s$ are calculated first. Values outside the interval from the mean minus $3s$ to the mean plus $3s$ are then excluded, and the sample standard deviation of the retained values is reported as the truncated RMS. The selection is applied once, using the original distribution.

\begin{figure*}[ht!]
\centering
\subfloat[$0^\circ$ incidence.]{%
\includegraphics[width=0.49\textwidth]{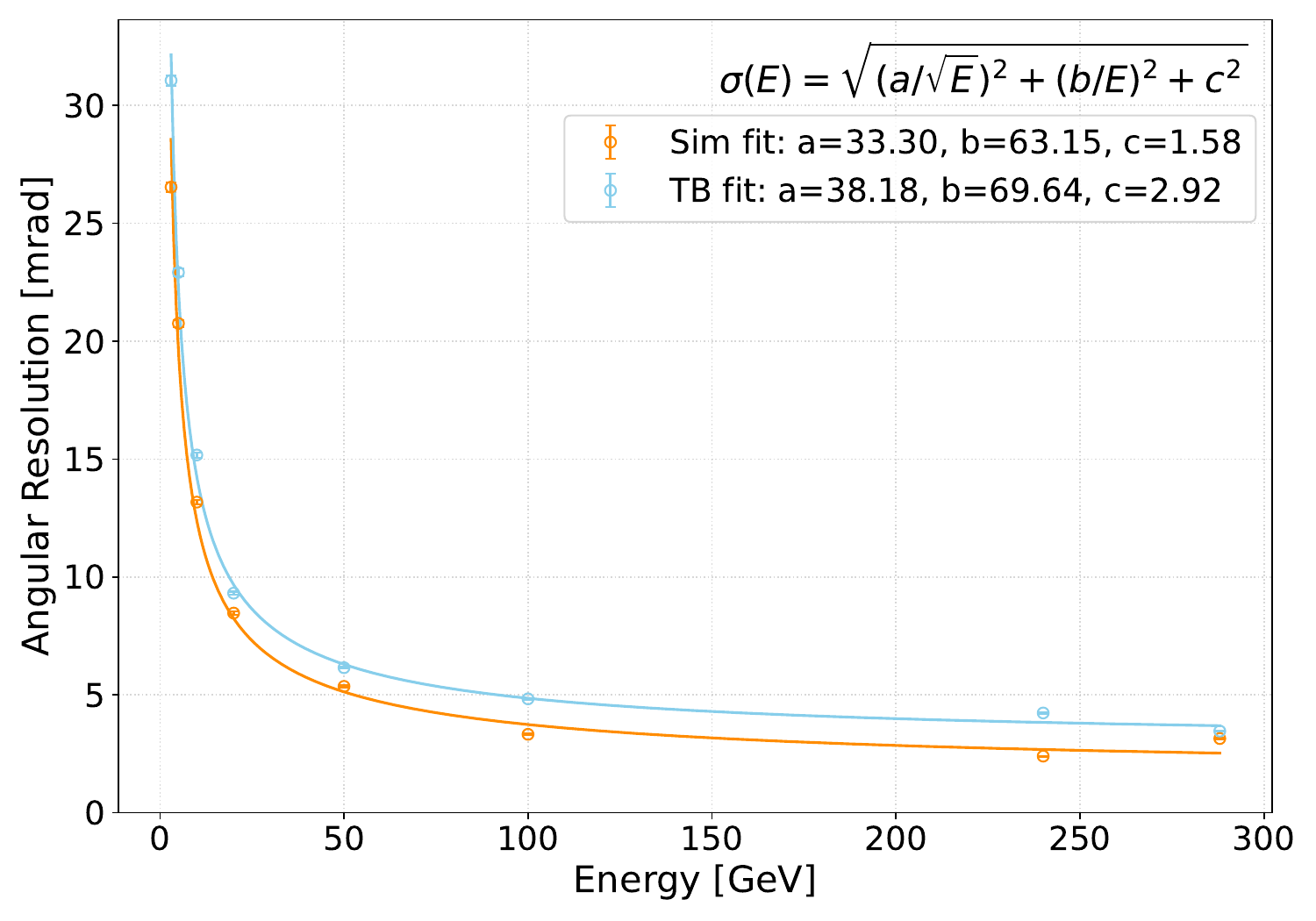}}
\hfill
\subfloat[$3^\circ$ incidence.]{%
\includegraphics[width=0.49\textwidth]{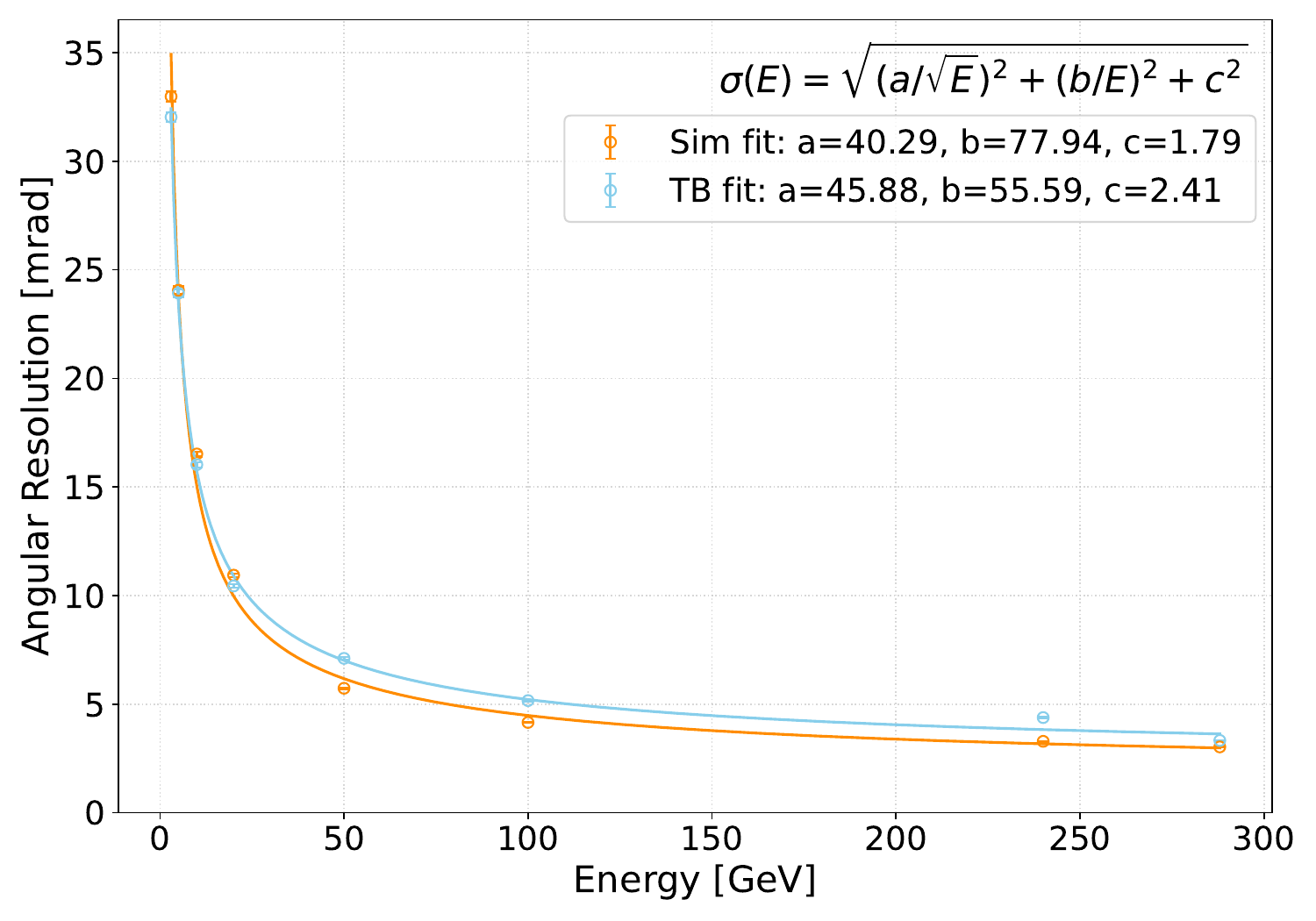}}
\caption[Energy dependence of the angular resolution.]{Angular resolution, measured by the $3\sigma$-truncated RMS, as a function of beam energy for test-beam data and simulation at $0^\circ$ and $3^\circ$ incidence. The curves are separate fits of Eq.~\ref{eq:angular_resolution}; their coefficients are shown in the panels.}
\label{fig:angular_resolution_fits}
\end{figure*}

Figures~\ref{fig:angular_resolution_fits}a and~\ref{fig:angular_resolution_fits}b show the energy dependence at $0^\circ$ and $3^\circ$ incidence, respectively. The data and simulation are fitted separately with the calorimeter-motivated form
\begin{equation}
  \sigma_\theta(E) = \sqrt{\frac{a^2}{E} + \frac{b^2}{E^2} + c^2},
  \label{eq:angular_resolution}
\end{equation}
where $E$ is the nominal beam energy in GeV and $\sigma_\theta$ is in mrad. The fitted coefficients are given in the figure legends. At $0^\circ$, the test-beam truncated RMS is about $15\,\text{mrad}$ at $10\,\text{GeV}$ and below $10\,\text{mrad}$ at $20\,\text{GeV}$. The resolution improves with energy in both samples. The test-beam values are generally larger than the simulated values at high energy, which is likely caused by the beam divergence present in the real test-beam data.

%% file: sections/conclusions.tex
\section{Conclusions}
\label{sec:discussion}

Saturation is the main limitation of the energy measurement in this prototype. After a cell-level correction for the SiPM saturation, the measured electron energy resolution is $17.5\,\%/\sqrt{E} \oplus 5.2\,\%$, compared with $16.0\,\%/\sqrt{E} \oplus 4.6\,\%$ in simulation. The dynamic range of the readout is therefore being considered in the optimisation of the final detector \cite{Climescu:2025kdj}. The tuned simulation describes the electron response. The hadronic energy resolution, measured with hadrons that start showering in the HCAL, is $121\,\%/\sqrt{E} \oplus 16.5\,\%$ in data and $114\,\%/\sqrt{E} \oplus 14.3\,\%$ in simulation.

The beam test shows that the prototype can identify electrons, muons and hadrons over a wide energy range. In simulation from 3 to \SI{300}{\giga\electronvolt}, the boosted decision trees display excellent performance for all three classes. The cut-based selection does not reach this purity in all classes: its pion purity falls to 93\,\% and its muon efficiency to 94\,\% at \SI{300}{\giga\electronvolt}, and about 15\,\% of the pions at 3 and \SI{5}{\giga\electronvolt} are tagged as muons. It is, however, less sensitive to the off-track hits that are not modelled in low-energy muon events. In data, the beam compositions obtained with the two methods and with the template fit agree within about 2 percentage points in the hadron runs, and within about 5 points in the electron runs from \SI{10}{\giga\electronvolt} upwards.

Over all energies, pion misidentification as muons is 0.7\,\% for the boosted decision trees and 3.6\,\% for the cut-based selection in simulation. The cut-based value is dominated by the energies from 3 to \SI{10}{\giga\electronvolt}, where 8--16\,\% of the pions are tagged as muons; above \SI{15}{\giga\electronvolt} it is at or below 1\,\%.

The direction of electromagnetic showers is reconstructed with the thin-bar layers alone. At $0^\circ$ incidence, the truncated angular RMS is about \SI{15}{\milli\radian} at \SI{10}{\giga\electronvolt} and below \SI{10}{\milli\radian} at \SI{20}{\giga\electronvolt}. The global shower fit recovers the shower direction also when the central channels are clipped by the ADC saturation. The resolution improves with energy in both data and simulation. Beam divergence and differences between the test-beam and simulated samples may contribute to the remaining discrepancy. The prototype has a gap of \SI{17}{\centi\metre} between the two ECAL sections and no high-resolution layers, whereas the SHiP design foresees a gap of about \SI{1}{\metre} and three high-resolution layers. Both are expected to considerably improve the angular resolution.

%% file: sections/acknowledgments.tex
\begin{acknowledgements}
We thank the CERN beamline team for providing the beams and for their support during the beam test. We express our gratitude to Luca Marsicano for their useful comments and to Andrea Celentano for gracefully lending us an extra DT5202 unit. Matei Climescu has received support from the FWO, under grant no. 12A4O26N (Belgium).
\end{acknowledgements}

\noindent\textbf{Data Availability Statement} This manuscript has associated data, and the data can be made available upon reasonable request.

\noindent\textbf{Code Availability Statement} This manuscript has associated code/software in a data repository which is made available under \url{https://github.com/matclim/DD4SHiP/tree/master}.